\documentclass{article}

\usepackage{microtype}
\usepackage{graphicx}
\usepackage{booktabs}
\usepackage{array}
\usepackage{xurl}
\usepackage[hyperfootnotes=false]{hyperref}

\usepackage[preprint]{icml2026}
\hypersetup{pdfsubject={}}

\usepackage{amsmath}
\usepackage{amssymb}
\usepackage{mathtools}
\usepackage{amsthm}
\usepackage{xcolor}
\usepackage{fontawesome5}

\theoremstyle{plain}
\newtheorem{proposition}{Proposition}[section]

\graphicspath{{figures/}}
\newcommand{\tstyle}{\footnotesize\setlength{\tabcolsep}{3.7pt}\renewcommand{\arraystretch}{1.08}}

\icmltitlerunning{TFM-Rank: Efficient In-Context Learning to Rank with Tabular Foundation Models}

\begin{document}

\twocolumn[
\icmltitle{TFM-Rank: Efficient In-Context Learning to Rank\texorpdfstring{\\}{ } with Tabular Foundation Models}

\icmlsetsymbol{equal}{*}

\begin{icmlauthorlist}
\icmlauthor{Maojun Sun}{polyu}
\icmlauthor{Yancheng Yuan}{polyu}
\icmlauthor{Binyan Jiang}{polyu}
\icmlauthor{Ruijian Han}{polyu}
\icmlauthor{Jian Huang}{polyu}
\end{icmlauthorlist}

\begin{center}
\vskip 0.04in
\small
\href{https://stephen-smj.github.io/TFM-Rank/}{\textcolor{black}{\faGlobe}~Webpage}
\qquad
\href{https://github.com/Stephen-SMJ/TFM-Rank}{\textcolor{black}{\faGithub}~Code}
\qquad
\href{https://huggingface.co/Stephen-SMJ/TFM-Rank-Adapters}{\raisebox{-0.16em}{\includegraphics[height=1.05em]{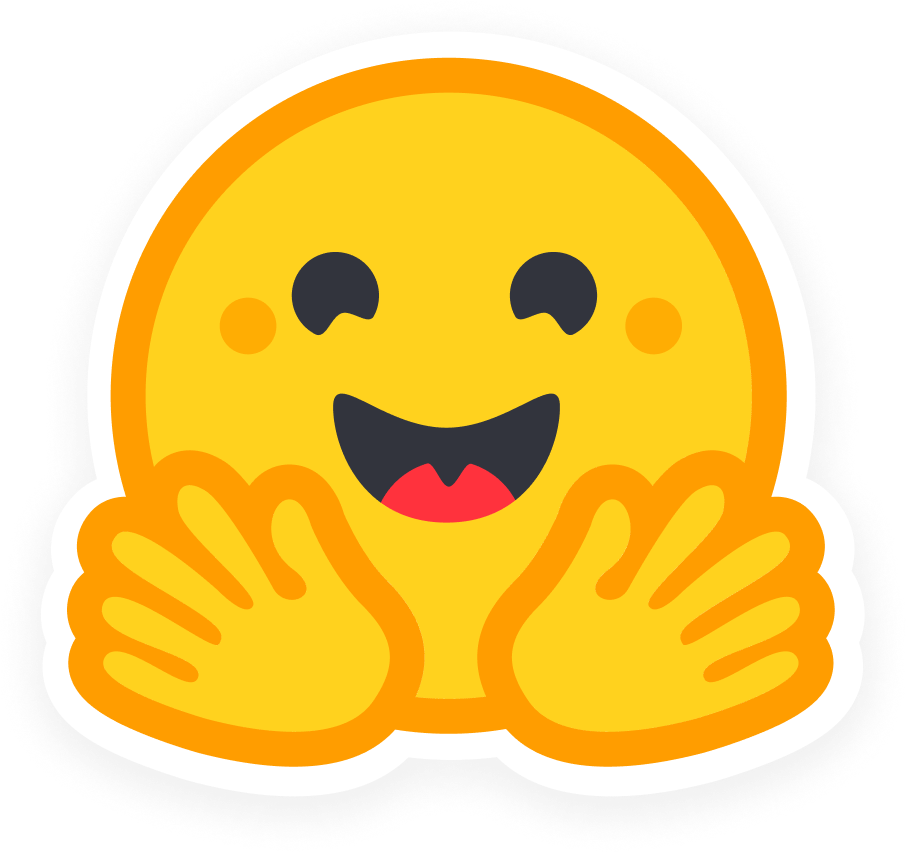}}~TFM-Rank}
\end{center}

\icmlaffiliation{polyu}{The Hong Kong Polytechnic University}
\icmlcorrespondingauthor{Yancheng Yuan}{yancheng.yuan@polyu.edu.hk}
\icmlcorrespondingauthor{Binyan Jiang}{by.jiang@polyu.edu.hk}
\icmlcorrespondingauthor{Ruijian Han}{ruijian.han@polyu.edu.hk}
\icmlcorrespondingauthor{Jian Huang}{j.huang@polyu.edu.hk}

\icmlkeywords{Learning to Rank, Tabular Foundation Models, In-Context Learning, Context Compression, Pairwise Ranking}

\vskip 0.14in
]

\printAffiliationsAndNotice{}

\begin{abstract}
Tabular foundation models (TFMs) enable in-context learning to rank, but their limited context windows hinder applications in large-scale search and recommendation. Per-query retrieval preserves local relevance but repeatedly encodes overlapping historical data, whereas a single shared context sacrifices query specificity. To address this trade-off, we propose TFM-Rank, which combines three components: (i) Adaptive Query Clustering to group historical queries with similar candidate features, (ii) Anchored Compression to construct compact, reusable contexts that preserve within-query relevance contrasts, and (iii) a Shared Ranking Adapter trained on pairwise preferences to refine the frozen TFM's predictions. We also introduce TFM-Rank Lite, a training-free variant that omits the adapter and substantially reduces offline preparation costs. Across eight search and recommendation benchmarks and seven context budgets, TFM-Rank ranks first among 28 configurations with a mean NDCG@10 of $0.7167$, while TFM-Rank Lite reaches $0.7082$ NDCG@10 at much higher efficiency, placing both variants on the accuracy--time Pareto frontier. With TabPFN-3.5, TFM-Rank and TFM-Rank Lite rank 160 queries $7.3\times$ and $48.7\times$ faster than per-query retrieval, respectively.
\end{abstract}

\section{Introduction}
\label{sec:introduction}

\begin{figure}[t]
\centering
\includegraphics[width=\columnwidth]{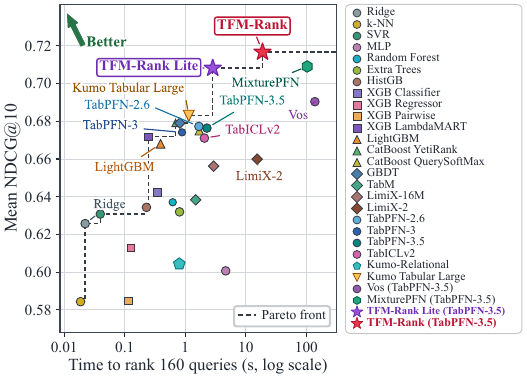}
\caption{Mean NDCG@10 versus end-to-end runtime for 160 queries across eight benchmarks and seven context budgets. Runtime includes setup and model training where applicable. Both TFM-Rank variants lie on the Pareto frontier (dashed line), with TFM-Rank achieving the highest mean NDCG@10 among all 28 configurations.}
\label{fig:inputrank}
\end{figure}
\begin{figure*}[t]
\centering
\includegraphics[width=\textwidth]{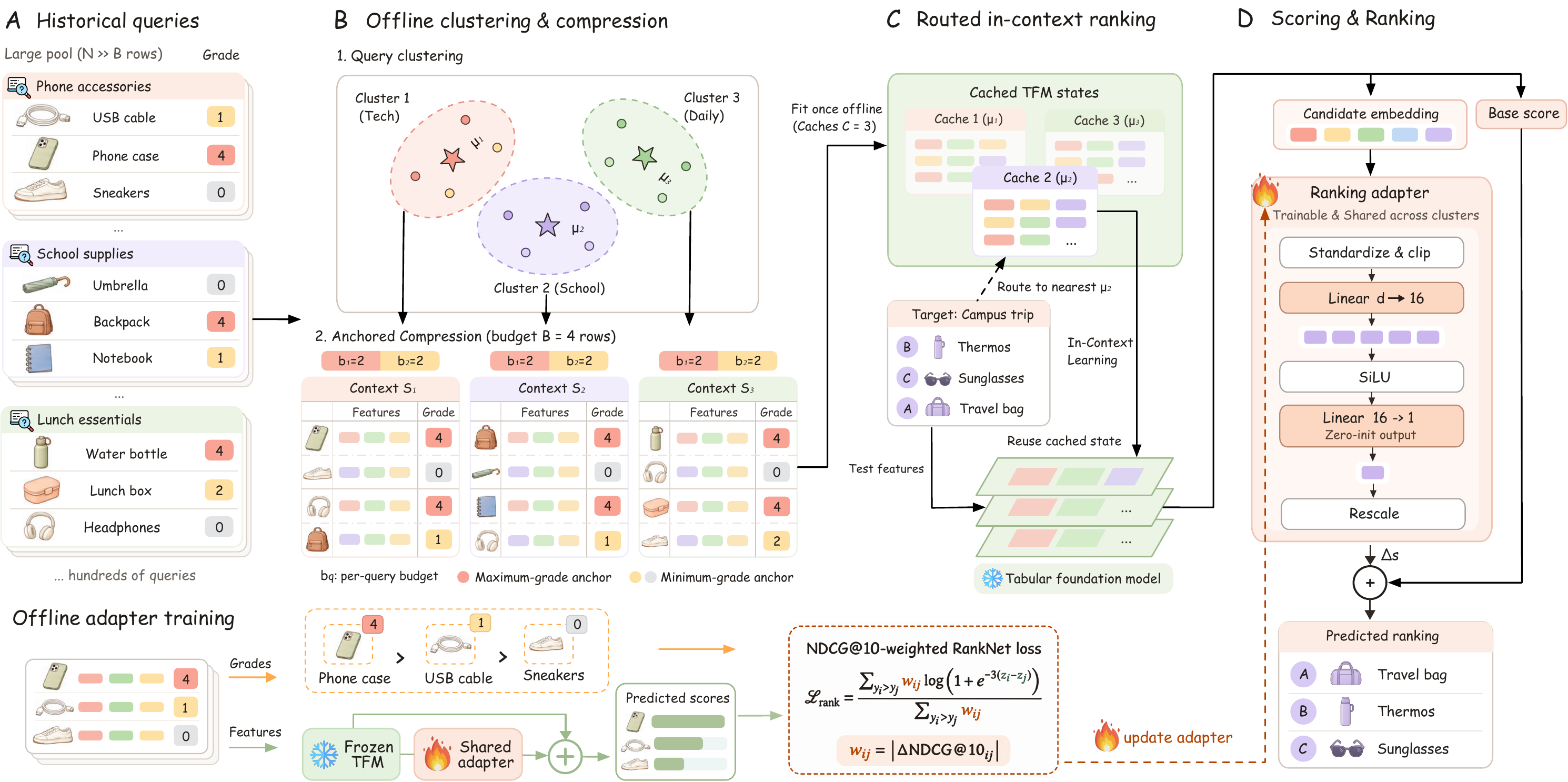}
\caption{Overview of \textbf{TFM-Rank}. (A--B) We cluster historical queries and construct compact contexts via Anchored Compression. (C) Each incoming query uses the cached context of its nearest cluster. (D) The shared adapter refines the frozen TFM's scores through learned residuals $\Delta s$. Lite omits the adapter. \textbf{Bottom.} The adapter is trained offline on within-list pairwise preferences.}
\label{fig:method}
\end{figure*}

Learning to rank (LTR) is widely used in web search, e-commerce, and personalized recommendation~\citep{liu2011}.
Traditional tabular LTR methods, such as LambdaMART and YetiRank~\citep{lambda,yetirank}, rely on gradient-boosted decision trees (GBDTs) to learn task-specific ranking functions from labeled candidate lists.
Recent advances in tabular foundation models (TFMs), including TabPFN~\citep{tabpfn35}, TabICLv2~\citep{tabicl2}, and LimiX~\citep{limix2}, have enabled ranking through in-context learning (ICL), where pretrained models predict candidate relevance by conditioning on historical examples without parameter updates.

However, applying TFMs to large-scale search and recommendation systems remains challenging due to their limited context windows.
Historical ranking data typically exceed the available context budget, creating a trade-off between ranking effectiveness and computational efficiency.
Per-query retrieval~\citep{vos2026} preserves local relevance patterns but repeatedly encodes overlapping historical data across requests, whereas a single shared context enables efficient inference at the expense of query specificity.

Moreover, ranking depends on the relative relevance of candidates within each query.
Under limited context budgets, uniform sampling may discard highly relevant candidates and consequently weaken the relevance contrasts essential for ranking.
Another challenge arises from the mismatch between the prediction objectives of pretrained TFMs and ranking objectives.
While TFMs typically predict individual relevance grades, ranking metrics such as normalized discounted cumulative gain (NDCG)~\citep{ndcg} emphasize the relative ordering of candidates, particularly at higher positions.

To address these challenges, we propose \textbf{TFM-Rank}, a framework for efficient in-context learning to rank with tabular foundation models.
As illustrated in Figure~\ref{fig:method}, TFM-Rank consists of three key components.
First, Adaptive Query Clustering groups historical queries based on their candidate features and dynamically selects the number of clusters to balance query specificity and context reuse.
Second, Anchored Compression constructs a compact context for each cluster while preserving within-query relevance contrasts.
Each context is cached and reused by incoming queries routed to its corresponding cluster.
Third, a Shared Ranking Adapter learns from NDCG-weighted pairwise preferences across historical queries to align the predictions of the frozen TFM with ranking objectives.
We further introduce \textbf{TFM-Rank Lite}, a faster training-free variant that omits the ranking adapter.

Our main contributions are summarized as follows.

\noindent\textbf{(1)} We investigate the trade-off between ranking effectiveness and computational efficiency in in-context learning to rank, providing theoretical analyses of contrast preservation, cluster selection, and context reuse.

\noindent\textbf{(2)} We propose TFM-Rank, which integrates adaptive query clustering, ranking-specific context compression, and lightweight preference learning to enable efficient ranking with TFMs.

\noindent\textbf{(3)} Through controlled ablation studies, we demonstrate that each component of TFM-Rank contributes to improved ranking performance.

\noindent\textbf{(4)} Averaged over seven budgets, TFM-Rank improves NDCG@10 over per-query retrieval on all eight benchmarks. TFM-Rank Lite also improves mean NDCG@10 while achieving a $48.7\times$ speedup for ranking 160 queries (Figure~\ref{fig:inputrank}).

\section{Related Work}
\label{sec:related}

\textbf{In-context learning for tabular data.}
Recent studies have explored various strategies for scaling tabular foundation models beyond their context windows.
LoCalPFN~\citep{localpfn} combines nearest-neighbor retrieval with task-specific fine-tuning, while TuneTables~\citep{tunetables} employs soft prompt tuning to distill training data into compact synthetic contexts.
MixturePFN~\citep{xu2025mixture} partitions training instances into clusters and routes incoming instances to their corresponding local contexts.
These approaches have advanced the scalability and effectiveness of in-context learning for tabular classification. Extending these advances to ranking introduces the additional challenge of capturing relative relevance among candidates for the query.

\textbf{In-context learning to rank.}
Recent work by \citet{vos2026} applies prior-data fitted networks to ranking through query-level retrieval.
In parallel, prior studies on data selection for ranking reduce annotation costs~\citep{cover2022} and improve training efficiency~\citep{selgb2018,highlow2023}, while pairwise methods such as RankNet~\citep{ranknet} and LambdaRank~\citep{lambda} learn directly from relative candidate preferences.
However, integrating ranking-specific supervision with efficient context construction and reuse remains underexplored.
TFM-Rank addresses this gap through Anchored Compression, adaptive query clustering, and a shared ranking adapter trained on pairwise preferences.

\section{Methods}
\label{sec:method}

As shown in Figure~\ref{fig:method}, TFM-Rank clusters historical queries into reusable contexts via Anchored Compression, routes each incoming list to a single cluster, and refines the frozen TFM's scores with a shared ranking adapter.
Let $\mathcal H=\{(X_q,y_q)\}_{q=1}^{Q}$ denote the labeled history.
Each historical query $q$ contains a list of $n_q$ candidates (which can vary across queries and datasets), represented by feature vectors $X_q=(x_{qi})_{i=1}^{n_q}$ and integer relevance grades $y_q=(y_{qi})_{i=1}^{n_q}$.
Given a new query $t$ with candidate list $X_t$, we aim to rank its candidates using at most $B$ of the $N=\sum_q n_q$ historical rows as context.

We construct $C$ contexts $S_1,\ldots,S_C$ of $B$ rows each and route the entire list $X_t$ to a single cluster $c=r(X_t)\in\{1,\ldots,C\}$.
Conditioned on $S_c$, the frozen TFM takes each candidate feature vector $x_{ti}$ and outputs a scalar prediction $f_\theta(x_{ti}\mid S_c)\in\mathbb R$ (regression output, or expected grade under predicted class probabilities for classification backbones) and a representation vector $h_{ti}$.
Given the standardized and clipped representation $\tilde h_{ti}$, the adapter $g_\phi$ outputs a scalar correction, yielding the final scalar ranking score
\begin{equation}
  s_{ti}=f_\theta(x_{ti}\mid S_c)+\tau g_\phi(\tilde h_{ti}),
  \label{eq:score}
\end{equation}
where $s_{ti}\in\mathbb R$ is computed separately for each candidate $i$ of query $t$, and $\tau$ is the standard deviation of relevance grades in the lists eligible for adapter training.
We rank the candidates of query $t$ in descending order of $s_{ti}$.
TFM-Rank Lite uses the same router and contexts with $g_\phi\equiv 0$, skipping adapter training and score correction.

\subsection{Adaptive Query Clustering and Routing}
\label{sec:method-cluster}

We represent each historical query $q$ by a vector $u_q$ derived from the mean features of its candidates, with preprocessing details provided in Appendix~\ref{app:setup}.
We then apply $k$-means clustering to partition historical queries into $C$ clusters, letting $\mu_c$ denote the center of cluster $c$.
We define a routing function $r(X_t)\in\{1,\ldots,C\}$ that maps an incoming candidate list $X_t$ (summarized as $u_t$) to the index of its nearest cluster center:
\[
  r(X_t)=\arg\min_{1\le c\le C}\|u_t-\mu_c\|_2^2.
\]

The choice of $C$ determines how widely each context is shared, with $C=1$ yielding a single global context.
For each task, backbone, history draw, and budget, we evaluate $C\in\{1,2,3,4\}$ before adapter training.
We select the cluster count $C^\star$ that maximizes the frozen TFM's mean NDCG@10 on a held-out validation set disjoint from both the historical pool and the test set, breaking ties in favor of fewer clusters. Each cluster $c$ is associated with a context $S_c$ constructed offline and reused across all incoming queries routed to that cluster.

\subsection{Anchored Compression}
\label{sec:method-compress}

Uniform row sampling favors longer lists and can discard rare high-grade candidates, weakening the relevance contrasts needed for ranking.
Anchored Compression builds a $B$-row context $S_c$ for each cluster in one straightforward pass: it first assigns each selected list a balanced quota and then selects grade extremes before filling the remaining slots.

Within cluster $c$, we sample up to $B/2$ historical queries uniformly without replacement (ensuring at least two rows per list).
To divide the $B$ rows evenly across the selected set $\mathcal U_c$, we cap long lists at a common maximum depth $h$ (keeping shorter lists of length $n_q\le h$ in full) using the largest integer $h$ with $\sum_{q\in\mathcal U_c}\min(n_q,h)\le B$, giving each query a quota $b_q=\min(n_q,h)$.
Any leftover rows are randomly added, at most one per query, to lists with unused candidates so the context reaches exactly $B$ rows.

From each selected list with $b_q$ slots, we sample without replacement.
If all candidates share the same grade, we sample uniformly.
Otherwise, we retain both extremes as anchors: at least one top-grade item (roughly $\lfloor b_q/3\rfloor$, capped by available top items $a_q$, or more when lower grades cannot fill $b_q$) and one lowest-grade item, filling the remaining slots randomly from unused lower-grade items (Appendix~\ref{app:proofs}).
By construction, every mixed-grade list keeps its full grade range $\max_i y_{qi}-\min_i y_{qi}$, whereas uniform sampling misses all $a_q$ top-grade items with probability $\binom{n_q-a_q}{b_q}/\binom{n_q}{b_q}$ ($1-b_q/n_q$ when $a_q=1$, e.g., 90\% at $b_q=4, n_q=40$).

\subsection{Shared Ranking Adapter}
\label{sec:method-adapter}

The adapter learns to prioritize candidate pairs whose relative order has the largest impact on NDCG@10.
The frozen TFM encodes local context information within each candidate representation $h_{qi}$, enabling a single adapter to be shared across all clusters.

\paragraph{Training data.}
We sample historical queries with at least two distinct relevance grades and use all their candidates for adapter training, including those omitted during compression.
To prevent label leakage, we exclude each training query from the context used to compute its base scores and representations.
Queries absent from all cached contexts directly reuse their assigned contexts.
For the remaining queries, we employ two-fold cross-fitting by randomly partitioning the historical queries into two folds and constructing contexts for each fold from the other, while keeping the cluster centers fixed.

\paragraph{Ranking objective.}
Let $s_{qi}\in\mathbb R$ denote the predicted score from Eq.~\eqref{eq:score} for candidate $i$ of training query $q$, with normalized score $z_{qi}=s_{qi}/\tau$, and let $\mathcal P_q=\{(i,j):y_{qi}>y_{qj}\}$ be the set of candidate pairs where $i$ has a higher true grade than $j$.
For each pair, we compute a swap weight $w_{qij}$ equal to the absolute change in NDCG@10 from swapping candidates $i$ and $j$ at their current predicted ranks $r_i,r_j$:
\[
 w_{qij}=\frac{|G(y_{qi})-G(y_{qj})|\,|D(r_i)-D(r_j)|}{\operatorname{IDCG@10}_q},
\]
where $G(y)=2^y-1$ is the relevance gain and $D(r)=\mathbf 1\{r\le10\}/\log_2(1+r)$ is the position discount (zero beyond rank $10$, so errors near the top receive much larger weight).
Holding these weights fixed within each gradient step, we minimize the weighted RankNet loss~\citep{ranknet,lambda}
\begin{equation}
 \mathcal L_q =
 \frac{\displaystyle\sum_{(i,j)\in\mathcal P_q}
 w_{qij}\log\!\left(1+e^{3(z_{qj}-z_{qi})}\right)}
 {\displaystyle\max\!\left(10^{-8},\sum_{(i,j)\in\mathcal P_q}w_{qij}\right)} .
 \label{eq:rankloss}
\end{equation}
Dividing by the sum of pair weights takes a weighted average per list, preventing long lists with many pairs from dominating the gradient.

\paragraph{Adapter architecture and optimization.}
We standardize each coordinate of $h_{qi}$ using eligible training rows and clip the result to $[-6,6]$.
The adapter $g_\phi(h)=v^\top\operatorname{SiLU}(Wh)$ has 16 hidden units and no biases, outputting a single scalar correction per candidate.
We initialize $v$ to zero so that the initial scores match TFM-Rank Lite.
Only $W$ and $v$ receive gradients, giving $16{,}400$ trainable parameters for $1{,}024$-dimensional representations.

At each step, we sample 64 lists with replacement.
For each list, we add a mean-squared regularization term $0.05\,n_q^{-1}\sum_{i=1}^{n_q} g_\phi(\tilde h_{qi})^2$ to Eq.~\eqref{eq:rankloss} to keep the learned score corrections small relative to the frozen TFM predictions, then average over the batch.
We select the checkpoint with the highest validation NDCG@10 among steps 16, 48, and 128.
At inference, we use this adapter with the original cached contexts (Algorithm~\ref{alg:rank}).

\begin{algorithm}[t]
\caption{TFM-Rank}
\label{alg:rank}
\begin{algorithmic}[1]
\REQUIRE History $\mathcal H$, validation set $\mathcal V$, budget $B$, frozen TFM $f_\theta$, query $X_t$

\STATE \textbf{Offline Preparation}
\FOR{$C=1,\ldots,C_{\max}$}
    \STATE $\{(\mu_c,\mathcal H_c)\}_{c=1}^{C}
    \leftarrow \operatorname{KMeans}(\{u_q\},C)$
    \STATE $S_c \leftarrow \operatorname{AnchoredCompression}
    (\mathcal H_c,B),\ \forall c$
    \STATE $\mathcal M_C \leftarrow \{(\mu_c,S_c)\}_{c=1}^{C}$
    \STATE $v_C \leftarrow
    \operatorname{NDCG@10}_{\mathcal V}(f_\theta,\mathcal M_C)$
\ENDFOR
\STATE $C^\star \leftarrow \min\arg\max_C v_C$
\STATE Cache $\mathcal M_{C^\star}$
\STATE Train $g_\phi$ via Eq.~\eqref{eq:rankloss}
(skip for Lite)

\STATE \textbf{Online Inference}
\STATE $c \leftarrow \arg\min_j\|u_t-\mu_j\|_2^2$
\STATE $s_{ti} \leftarrow f_\theta(x_{ti}\mid S_c)
+\tau g_\phi(\tilde h_{ti}),\ \forall i$
\STATE \textbf{return} $\operatorname{argsort}^{\downarrow}_i(s_{ti})$
\end{algorithmic}
\end{algorithm}

\begin{figure*}[t]
\centering
\includegraphics[width=\textwidth]{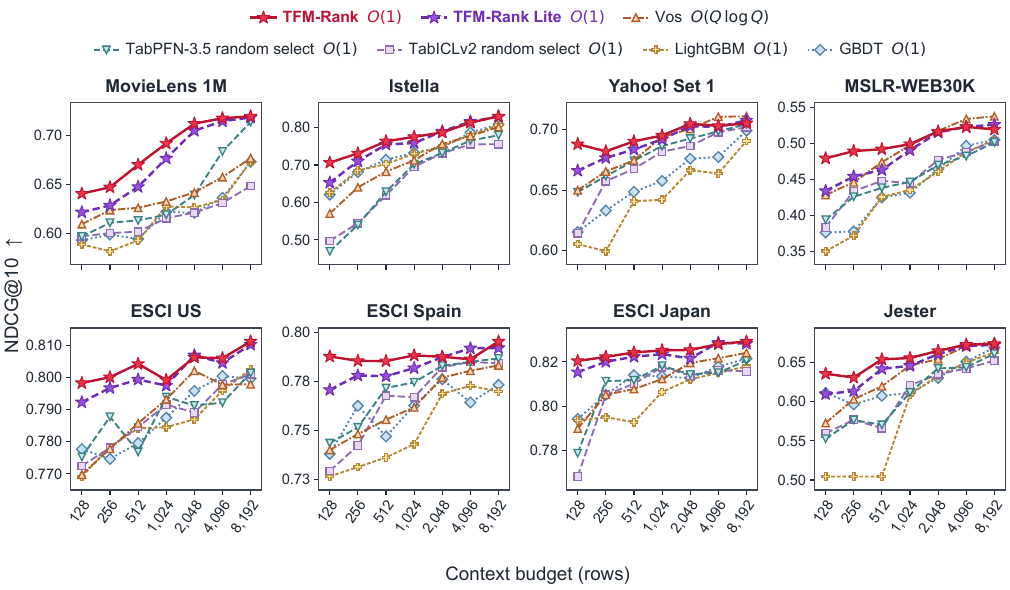}
\caption{Test NDCG@10 as the row budget grows from 128 to 8,192. Each point averages three draws of the historical pool. The two TFM-Rank variants and Vos use TabPFN-3.5. GBDT selects a tree ranker on validation data. Complexity labels refer only to online context lookup as the number of historical queries $Q$ grows.}
\label{fig:budgetrows}
\end{figure*}

\subsection{Theoretical Analysis}
\label{sec:method-theory}

We analyze the bias--variance trade-off in choosing the cluster count and the break-even point of context reuse (proofs and anchor-quota details in Appendix~\ref{app:proofs}).

\begin{proposition}[Locality and sample size]
\label{prop:bias-variance}
Fix a candidate feature vector $x$ and assume its expected grade $\eta_q$ is $L$-Lipschitz in $u_q$.
Let $c(q)$ denote the cluster of $q$ in a fixed partition.
For each cluster $c$ of size $Q_c$, suppose that $\hat\eta_c$ is unbiased for the cluster mean of $\eta_q$ and has variance at most $\sigma^2/m_c^\alpha$ given $m_c$ representative lists, where $0<\alpha\le1$.
With $W(C)=Q^{-1}\sum_q\|u_q-\mu_{c(q)}\|_2^2$, we have
\begin{equation}
 \frac{1}{Q}\sum_q\mathbb E[(\hat\eta_{c(q)}-\eta_q)^2]
 \le L^2 W(C)+\sum_c\frac{Q_c}{Q}\frac{\sigma^2}{m_c^\alpha}.
 \label{eq:bv-bound}
\end{equation}
\end{proposition}

The first term $L^2 W(C)$ captures bias from within-cluster query dispersion and typically shrinks as $C$ increases, while the second term captures estimation variance and grows if clusters become too small to supply enough representative lists ($m_c\le\min\{Q_c,\lfloor B/\bar b\rfloor\}$ for average list quota $\bar b$).
Due to variations in query heterogeneity and effective sample size across tasks and budgets, we select $C^\star$ adaptively using validation NDCG@10.
We next quantify when context reuse offsets its offline preparation cost.

\begin{proposition}[Break-even point for context reuse]
\label{prop:amortization}
Let $K_R,K_V$ denote the offline preparation costs of TFM-Rank and per-query retrieval (Vos), respectively, and $t_R,t_V$ their mean costs per online request.
The total time saved by TFM-Rank over $T$ requests is
\begin{equation}
 \Delta(T)=T(t_V-t_R)-(K_R-K_V).
 \label{eq:savings}
\end{equation}
If $t_V>t_R$, TFM-Rank has lower total runtime whenever $T>(K_R-K_V)/(t_V-t_R)$.
\end{proposition}

In Eq.~\eqref{eq:savings}, $t_V-t_R$ denotes the per-request time saved by reusing cached states and $K_R-K_V$ denotes the extra upfront cost (context construction, representation extraction, and adapter training).
For $d$-dimensional query vectors, routing costs $O(C^\star d)$ per request, independent of $Q$ for fixed $C^\star$ and $d$, whereas our implementation of Vos computes and sorts similarities to all historical queries in $O(Qd+Q\log Q)$ time.
While approximate nearest-neighbor indexing reduces lookup time, it does not reduce the dominant cost of fitting each retrieved context.

\section{Experimental Setting}
\label{sec:experiments}

\begin{figure*}[t]
\centering
\includegraphics[width=\textwidth]{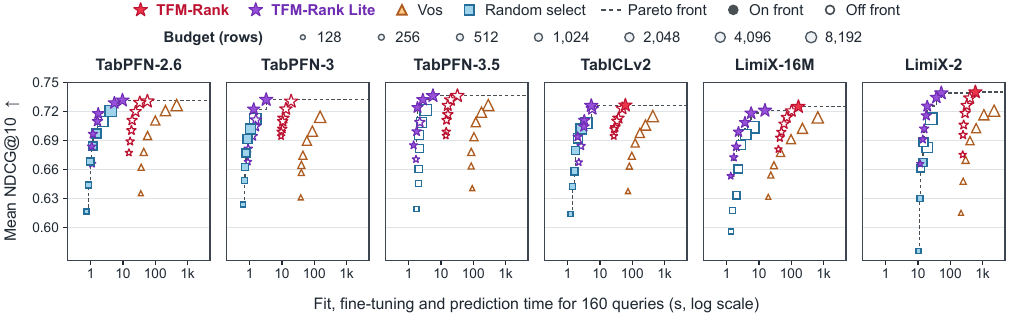}
\caption{Ranking quality and runtime across six backbones (mean NDCG@10 and median runtime over eight tasks and three history draws per budget). Larger markers denote larger contexts; filled markers lie on the Pareto frontier.}
\label{fig:crossbackbone}
\end{figure*}

\newcommand{\RQone}{How well does TFM-Rank perform?}
\newcommand{\RQtwo}{Is TFM-Rank effective across different backbones?}
\newcommand{\RQthree}{How much does each component contribute?}
\newcommand{\RQfour}{How does the number of clusters affect ranking performance?}
\newcommand{\RQfive}{How does context reuse improve inference efficiency?}

\paragraph{Datasets.}
We evaluate TFM-Rank on eight benchmarks spanning three domains: web search (MSLR-WEB30K, Yahoo! Set~1, and Istella), product search (ESCI US, Spain, and Japan), and recommendation (MovieLens~1M and Jester).

\paragraph{Baselines.}
We compare TFM-Rank and TFM-Rank Lite with per-query retrieval~\citep{vos2026}, random context selection, MixturePFN~\citep{xu2025mixture}, and conventional machine learning and learning-to-rank methods. TFM-based baselines use TabPFN-3.5 by default, and we further evaluate across six TFM backbones.

\paragraph{Evaluation.}
We evaluate five research questions using NDCG@10 across seven budgets ($128$--$8{,}192$ rows), three history draws, and 160 test queries per benchmark (details in Appendix~\ref{app:setup}).

\noindent\textbf{RQ1: \RQone} We evaluate TFM-Rank and TFM-Rank Lite against 26 baselines (28 configurations total) on ranking accuracy and end-to-end runtime for 160 queries, and compare per-benchmark scaling curves as the context budget grows from $128$ to $8{,}192$ rows (Figures~\ref{fig:inputrank} and~\ref{fig:budgetrows}).

\noindent\textbf{RQ2: \RQtwo} We evaluate TFM-Rank, TFM-Rank Lite, Vos, and random selection across six backbones from the TabPFN, TabICLv2, and LimiX families, fitting a separate adapter for each task, backbone, budget, and history draw (Figure~\ref{fig:crossbackbone}).

\noindent\textbf{RQ3: \RQthree} We ablate each component in the whole system (Table~\ref{tab:ablate}). For context ablations, shuffled assignments randomly reassigns historical queries while preserving cluster sizes; shuffled routes permutes query routes at fixed loads; and uniform sampling replaces grade anchors under equal per-query quotas. For adaptation ablations, Lite omits the adapter; cached only and uncached only restrict training targets to rows present in or omitted from any deployed context, respectively; pointwise loss switches to pointwise MSE; and per-cluster adapters fits a separate adapter per cluster.

\noindent\textbf{RQ4: \RQfour} We compare fixed cluster counts $C\in\{1,2,3,4\}$ against validation-based selection across all seven budgets for both TFM-Rank and TFM-Rank Lite (Figure~\ref{fig:cachecount}).

\noindent\textbf{RQ5: \RQfive} Using TabPFN-3.5 on a single RTX~4090 GPU, we evaluate inference time for 16 consecutive MSLR-WEB30K queries, online latency across seven benchmarks, and workload capacity across five benchmarks (Figure~\ref{fig:efficiency}).

\section{Results}
\label{sec:results}

\subsection{RQ1. \RQone}
\label{sec:results-main}

TFM-Rank achieves the highest mean NDCG@10 of $0.7167$ among all 28 configurations in Figure~\ref{fig:inputrank}, outperforming fine-tuned MixturePFN at $0.7091$ while running $5.5\times$ faster.
The training-free TFM-Rank Lite reaches $0.7082$ at $36.3\times$ the speed of MixturePFN, placing both TFM-Rank variants on the Pareto frontier.
Relative to per-query retrieval by Vos, TFM-Rank and Lite improve mean NDCG@10 by $2.63$ and $1.78$ points, while cutting the time to rank 160 queries from $138.26$\,s down to $18.85$\,s and $2.84$\,s, corresponding to $7.3\times$ and $48.7\times$ speedups.

Figure~\ref{fig:budgetrows} shows how performance scales with the context budget on each benchmark.
TFM-Rank outperforms tuned GBDT in all 56 task--budget combinations and outperforms Vos in 50 of 56, with both variants leading Vos on average at every budget.
At $B=128$, TFM-Rank improves over Vos by $5.41$ points on average, reaching gains of $13.60$ points on Istella and $5.09$ on MSLR-WEB30K, and still leads by $0.95$ points at $B=8{,}192$.
With only 128 context rows per request, TFM-Rank attains $0.6951$ mean NDCG@10, matching Vos at 1,024 rows with $0.6940$.
The adapter delivers its largest gain of $2.43$ points over Lite at $B=128$, and both variants converge to $0.7363$ at $B=8{,}192$. Full per-configuration results are provided in Appendix~\ref{app:setup}.

\subsection{RQ2. \RQtwo}
\label{sec:results-backbone}

Across all six backbones in Figure~\ref{fig:crossbackbone}, both TFM-Rank and Lite outperform Vos and random selection in all 42 backbone--budget combinations, and TFM-Rank further outperforms Lite in 37 of them.
TFM-Rank and Lite rank first and second on every backbone by mean NDCG@10 over the seven budgets, averaging $0.7109$ and $0.7036$ across all 42 combinations compared with $0.6829$ for Vos and $0.6692$ for random selection.
In model runtime for 160 queries, TFM-Rank achieves $2.1\times$ to $7.5\times$ speedups over Vos including adapter training, while Lite achieves $30.8\times$ to $55.7\times$ speedups. Detailed per-backbone results are provided in Appendix~\ref{app:results}.

\subsection{RQ3. \RQthree}
\label{sec:results-ablation}

\begin{table*}[t]
\caption{Ablations at fixed cluster counts. Mean NDCG@10 $\times 100$ and relative change from TFM-Rank. Pairwise denotes TFM-Rank with a shared adapter trained on all eligible candidates.}
\label{tab:ablate}
\vskip 0.06in
\centering\fontsize{8}{9.6}\selectfont
\setlength{\tabcolsep}{0pt}\renewcommand{\arraystretch}{1.26}
\newcommand{\ablChange}[1]{\,{\fontsize{6.5}{7}\selectfont (#1\%)}}
\begin{tabular*}{\linewidth}{@{\extracolsep{\fill}}lccccccccc@{}}
\toprule
 & \textbf{TFM-Rank} & \multicolumn{3}{c}{\textbf{Context ablations}} & \multicolumn{5}{c}{\textbf{Adaptation ablations}} \\
\cmidrule(lr){2-2}\cmidrule(lr){3-5}\cmidrule(lr){6-10}
\textbf{Dataset} & \shortstack{Full module\\(Pairwise)} & \shortstack{Shuffled\\assignments} & \shortstack{Shuffled\\routes} & \shortstack{Uniform\\sampling} & \shortstack{Lite\\(no adapter)} & \shortstack{Cached\\only} & \shortstack{Uncached\\only} & \shortstack{Pointwise\\loss} & \shortstack{Per-cluster\\adapters} \\
\midrule
MovieLens 1M & \textbf{68.56} & 67.98\ablChange{\textminus{}0.85} & 67.78\ablChange{\textminus{}1.14} & 66.66\ablChange{\textminus{}2.78} & 67.32\ablChange{\textminus{}1.81} & 67.24\ablChange{\textminus{}1.93} & \textbf{68.56}\ablChange{+0.01} & 68.10\ablChange{\textminus{}0.67} & 68.52\ablChange{\textminus{}0.06} \\
Istella & 77.22 & \textbf{77.29}\ablChange{+0.08} & 75.01\ablChange{\textminus{}2.86} & 70.97\ablChange{\textminus{}8.09} & 75.87\ablChange{\textminus{}1.75} & 75.69\ablChange{\textminus{}1.98} & 77.09\ablChange{\textminus{}0.17} & 76.00\ablChange{\textminus{}1.59} & 77.20\ablChange{\textminus{}0.04} \\
Yahoo! Set 1 & 69.55 & 68.78\ablChange{\textminus{}1.11} & 67.61\ablChange{\textminus{}2.79} & 69.15\ablChange{\textminus{}0.58} & 69.02\ablChange{\textminus{}0.77} & 68.94\ablChange{\textminus{}0.88} & 69.57\ablChange{+0.02} & 69.51\ablChange{\textminus{}0.06} & \textbf{69.62}\ablChange{+0.09} \\
MSLR-WEB30K & 50.27 & 49.53\ablChange{\textminus{}1.46} & 47.71\ablChange{\textminus{}5.10} & 48.97\ablChange{\textminus{}2.58} & 48.66\ablChange{\textminus{}3.20} & 48.47\ablChange{\textminus{}3.57} & 50.24\ablChange{\textminus{}0.05} & 50.32\ablChange{+0.10} & \textbf{50.75}\ablChange{+0.96} \\
ESCI US & 80.37 & \textbf{80.43}\ablChange{+0.08} & 80.10\ablChange{\textminus{}0.33} & 80.04\ablChange{\textminus{}0.41} & 80.11\ablChange{\textminus{}0.32} & 79.99\ablChange{\textminus{}0.46} & 80.29\ablChange{\textminus{}0.09} & 80.25\ablChange{\textminus{}0.14} & 80.33\ablChange{\textminus{}0.04} \\
ESCI Spain & 78.79 & 78.62\ablChange{\textminus{}0.21} & 78.48\ablChange{\textminus{}0.39} & 78.26\ablChange{\textminus{}0.67} & 78.27\ablChange{\textminus{}0.66} & 78.13\ablChange{\textminus{}0.84} & \textbf{78.85}\ablChange{+0.08} & 78.42\ablChange{\textminus{}0.47} & 78.71\ablChange{\textminus{}0.10} \\
ESCI Japan & \textbf{83.11} & 82.69\ablChange{\textminus{}0.51} & 82.89\ablChange{\textminus{}0.27} & 82.89\ablChange{\textminus{}0.27} & 82.85\ablChange{\textminus{}0.32} & 82.85\ablChange{\textminus{}0.32} & 83.08\ablChange{\textminus{}0.04} & 82.75\ablChange{\textminus{}0.44} & 83.03\ablChange{\textminus{}0.10} \\
Jester & 65.50 & 65.10\ablChange{\textminus{}0.61} & 65.02\ablChange{\textminus{}0.73} & 63.30\ablChange{\textminus{}3.36} & 64.47\ablChange{\textminus{}1.57} & 64.29\ablChange{\textminus{}1.84} & 65.40\ablChange{\textminus{}0.15} & 65.01\ablChange{\textminus{}0.75} & \textbf{65.61}\ablChange{+0.17} \\
\midrule
\textbf{Mean} & 71.67 & 71.30\ablChange{\textminus{}0.51} & 70.57\ablChange{\textminus{}1.53} & 70.03\ablChange{\textminus{}2.29} & 70.82\ablChange{\textminus{}1.19} & 70.70\ablChange{\textminus{}1.35} & 71.64\ablChange{\textminus{}0.05} & 71.29\ablChange{\textminus{}0.53} & \textbf{71.72}\ablChange{+0.07} \\
\bottomrule
\end{tabular*}
\end{table*}

Table~\ref{tab:ablate} reports the context and adaptation ablation results.
Compared with random cluster assignments and shuffled query routes, query clustering and nearest-center routing improve mean NDCG@10 by $0.37$ and $1.10$ points, respectively.
Anchored Compression yields the largest average gain of $1.64$ points over uniform sampling under identical per-query budgets, reaching $6.25$ points on Istella.
Fine-tuning the shared ranking adapter further improves performance on all eight benchmarks, raising mean NDCG@10 from $70.82$ to $71.67$ points, with all four component gains having $95\%$ paired bootstrap confidence intervals above zero.

In the adaptation ablations of Table~\ref{tab:ablate}, training exclusively on cached candidates yields $70.70$ points, whereas training exclusively on uncached candidates improves performance on all eight benchmarks to $71.64$ points, nearly matching the $71.67$ achieved by Pairwise with all eligible candidates. This indicates that the adapter effectively leverages historical preferences omitted during context compression.
Furthermore, our NDCG-weighted pairwise loss outperforms the pointwise loss by $0.38$ points, demonstrating the effectiveness of ranking-specific optimization. A shared adapter achieves comparable performance to per-cluster adapters at $71.67$ versus $71.72$ with a fixed parameter count.
More details are provided in Appendix~\ref{app:ablate} and Appendix~\ref{app:supervision}.

\begin{figure}[!tb]
\centering
\includegraphics[width=\columnwidth]{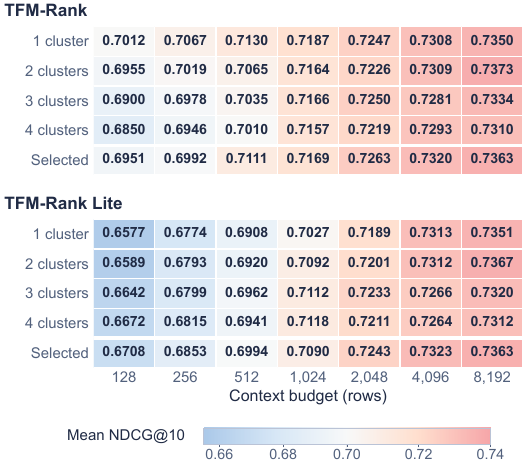}
\caption{Mean NDCG@10 across eight benchmarks by cluster count and context budget.}
\label{fig:cachecount}
\end{figure}

\begin{figure*}[!t]
\centering
\includegraphics[width=\textwidth]{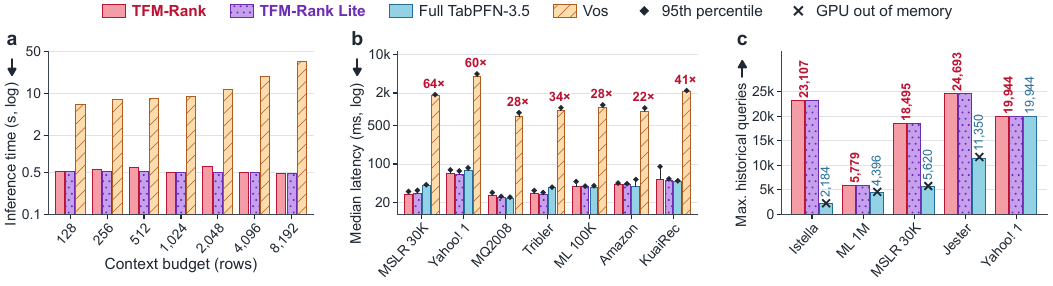}
\caption{Inference efficiency comparison on a single RTX~4090 GPU. (a) Inference time for 16 consecutive MSLR-WEB30K requests ($\downarrow$). (b) Warm latency ($\downarrow$) with median speedups over Vos. (c) Maximum number of historical queries processed successfully ($\uparrow$), with crosses marking the first out-of-memory (OOM) occurrence.}
\label{fig:efficiency}
\end{figure*}

\subsection{RQ4. \RQfour}
\label{sec:results-clusters}

Figure~\ref{fig:cachecount} shows how ranking accuracy varies with the cluster count $C$ across context budgets.
For TFM-Rank Lite, multiple clusters improve average NDCG@10 over a single global context, rising from $0.7020$ at $C=1$ to $0.7048$ at $C=3$--$4$, with the largest gain at $B=128$ from $0.6577$ to $0.6672$.
Adaptive selection further raises Lite's mean NDCG@10 to $0.7082$, outperforming every fixed cluster count.

For TFM-Rank, mean NDCG@10 shifts from $0.7186$ at $C=1$ to $0.7112$ at $C=4$. A single context performs best up to $1{,}024$ rows, while multi-cluster contexts lead at larger budgets, with $C=2$ reaching $0.7373$ at $B=8{,}192$.
Adaptive selection outperforms every fixed multi-cluster count and beats $C=1$ at all three budgets from $2{,}048$ to $8{,}192$ rows, or 31 of 56 settings overall.
This contrasting pattern indicates that global ranking adaptation can reduce the need for local context specialization at tight budgets.

\subsection{RQ5. \RQfive}
\label{sec:results-efficiency}

\paragraph{Inference efficiency.}
Figure~\ref{fig:efficiency}a compares inference time across different context budgets. Both TFM-Rank variants maintain consistently low inference times as the context budget increases. At $B=8{,}192$, both variants process 16 queries in approximately $0.48$\,s, achieving a $70.9\times$ speedup over Vos.
Context encoding accounts for $98.2\%$ of Vos's runtime, highlighting the computational benefits of context reuse. Moreover, on MSLR-WEB30K at $B=2{,}048$, the cumulative time savings $\Delta(T)$ become positive after only $26$--$27$ requests for TFM-Rank and $4$--$5$ requests for TFM-Rank Lite, demonstrating the rapid amortization of offline preparation costs.

\paragraph{Latency.}
Across seven serving workloads, median query latency after warm-up ranges from $26.7$ to $67.6$\,ms for TFM-Rank and from $23.9$ to $65.3$\,ms for Lite, as shown in Figure~\ref{fig:efficiency}b.
On MSLR-WEB30K, both variants achieve nearly identical median latencies of $28.2$ and $28.3$\,ms, indicating minimal online overhead from the adapter and delivering a $64.1\times$ speedup over the $1{,}806.6$\,ms latency of Vos.

\paragraph{Workload capacity.}
In Figure~\ref{fig:efficiency}c, both TFM-Rank variants process the full history on all five benchmarks using four $4{,}096$-row contexts, whereas full-context TabPFN exhausts GPU memory on four of five.
On Istella, TFM-Rank processes $7.29$ million candidates from $23{,}107$ historical queries while storing $16{,}384$ rows across four contexts and conditioning on only $4{,}096$ per request. Detailed latency, memory, and capacity measurements are provided in Appendix~\ref{app:serving}. 

Overall, context reuse eliminates redundant context encoding and replaces retrieval over the entire history with lightweight cluster routing. 
With a fixed cluster count and context budget, the inference cost remains independent of the historical data size, enabling efficient ranking at scale.

\section{Discussion}
\label{sec:discussion}

\paragraph{What drives adapter gains?}
A notable pattern in Table~\ref{tab:ablate} is that training the adapter solely on cached rows slightly lowers accuracy relative to Lite ($70.70$ vs.\ $70.82$), whereas training solely on uncached rows recovers nearly the full gain ($71.64$ vs.\ $71.67$).
One plausible explanation is that cached rows already inform the frozen TFM through in-context attention, leaving limited additional benefit from fine-tuning on those same examples.
Instead, lightweight adaptation helps primarily by absorbing preferences from historical candidates outside the $B$-row window.
This view also explains the budget scaling in Figure~\ref{fig:budgetrows}: adapter gains are largest at $B=128$, where most history lies outside the context, and taper as $B$ reaches $8{,}192$.

\paragraph{How many clusters are needed?}
Figure~\ref{fig:cachecount} reflects a related trade-off between local context specialization and global parameter adaptation.
Without fine-tuning, query clustering supplies local structure directly in context, making multi-cluster selection especially effective for Lite.
With a shared adapter trained across the full history, fewer and broader contexts work well at tight budgets, while multi-cluster contexts remain helpful at larger budgets.
Practitioners combining adapter training with small budgets can therefore favor fewer clusters, and jointly optimizing cluster selection with adapter training is a natural direction for future work.

\paragraph{Deployment considerations.}
With comparable online latency once prepared, the choice between TFM-Rank and TFM-Rank Lite depends on setup frequency and context budget.
TFM-Rank is preferable under tight budgets and relatively stable histories that amortize preparation over repeated requests, whereas Lite offers a faster training-free option when histories update frequently or larger contexts are available.

\section{Conclusion}
\label{sec:conclusion}

We introduced TFM-Rank, a framework for efficient in-context learning to rank with tabular foundation models that combines adaptive query clustering, Anchored Compression, and a shared ranking adapter, alongside a faster training-free variant, TFM-Rank Lite.
Across eight search and recommendation benchmarks and six TFM backbones, both variants improve mean ranking accuracy over per-query retrieval while reducing end-to-end runtime by up to $48.7\times$ and scaling to millions of historical candidates.

\clearpage
\section*{Impact Statement}
TFM-Rank advances the practical application of tabular foundation models in large-scale search and recommendation systems. By substantially reducing computational costs and enabling efficient ranking over millions of historical candidates on a single GPU, our framework has the potential to broaden access to advanced ranking technologies and facilitate their adoption in resource-constrained environments.

\section*{AI Disclosure Statement}
We used generative AI tools to assist with brainstorming research ideas, implementing portions of the experimental code, and drafting and polishing the manuscript. All AI-assisted outputs were reviewed and verified by the authors, who take full responsibility for the content of this paper.

\bibliography{references}

@inproceedings{vos2026,
  author = {Vos, David and Bhargav, Samarth and de Rijke, Maarten and Oosterhuis, Harrie},
  title = {Prior-Data Fitted Networks as Tabular Foundation Models for Ranking in Low-Data Settings},
  booktitle = {Proceedings of the 2026 International ACM SIGIR Conference on Innovative Concepts and Theories in Information Retrieval},
  year = {2026},
  pages = {414--424},
  publisher = {Association for Computing Machinery},
  address = {New York, NY, USA},
  doi = {10.1145/3805713.3820419}
}

@misc{tabpfn35,
  author = {J{\"a}ger, Benjamin and Erickson, Nick and Grinsztajn, L{\'e}o and Birkel, Felix and
    Fl{\"o}ge, Klemens and Key, Oscar and Kaya, K{\"u}r{\c{s}}at and K{\"u}bler, Jonas and
    Frankel, Ad{\`e}le and Schr{\"o}der, Tobias and Garg, Anurag and Metzen, Jan Hendrik and
    Salinas, David and Bing, Simon and Collins, Kristina and {\c{C}}elik, Tuana and
    Balazadeh, Vahid and Sidhoum, Lydia and Pereda, Tom{\'a}s and Roof, Brendan and
    Tschalzev, Andrej and Guo, Siyuan and Singer, Philipp and Purucker, Lennart and
    Robertson, Jake and Salmon, Marie and Jund, Philipp and Chen, Jerry and
    Kriuchkova, Diana and Cahu, Arthur and Kalfon, Eliott and Hayler, Adrian and
    Grab, Georg and Monteiro, Vitor and Wehrhahn, Lilly and Safaric, Dominik and
    Cornu, Clara and Arazi, Alan and Grace, Rylee and Alessi, Simone and Manium, Mihir and
    Sch{\"o}lkopf, Bernhard and LeCun, Yann and Hulsebos, Madelon and Gambhir, Sauraj and
    Hollmann, Noah and Hutter, Frank},
  title = {{TabPFN-3.5}: Technical Report},
  howpublished = {arXiv preprint arXiv:2609.17895},
  year = {2026},
  doi = {10.48550/arXiv.2609.17895}
}

@inproceedings{tabicl2,
  author = {Qu, Jingang and Holzm{\"u}ller, David and Varoquaux, Ga{\"e}l and Le Morvan, Marine},
  title = {{TabICLv2}: A Better, Faster, Scalable, and Open Tabular Foundation Model},
  booktitle = {Proceedings of the 43rd International Conference on Machine Learning},
  series = {Proceedings of Machine Learning Research},
  volume = {306},
  pages = {102477--102555},
  year = {2026},
  publisher = {PMLR},
  url = {https://proceedings.mlr.press/v306/qu26a.html}
}

@article{istella,
  author = {Dato, Domenico and Lucchese, Claudio and Nardini, Franco Maria and Orlando, Salvatore and Perego, Raffaele and Tonellotto, Nicola and Venturini, Rossano},
  title = {Fast Ranking with Additive Ensembles of Oblivious and Non-Oblivious Regression Trees},
  journal = {ACM Transactions on Information Systems},
  volume = {35},
  number = {2},
  articleno = {15},
  numpages = {31},
  pages = {1--31},
  year = {2016},
  doi = {10.1145/2987380}
}

@misc{mslr,
  author = {{Microsoft Research}},
  title = {Microsoft Learning to Rank Datasets},
  year = {2010},
  url = {https://www.microsoft.com/en-us/research/project/mslr/},
  howpublished = {Dataset}
}

@article{movielens,
  author = {Harper, F. Maxwell and Konstan, Joseph A.},
  title = {The {MovieLens} Datasets: History and Context},
  journal = {ACM Transactions on Interactive Intelligent Systems},
  volume = {5},
  number = {4},
  articleno = {19},
  numpages = {19},
  year = {2015},
  doi = {10.1145/2827872}
}

@article{jester,
  author = {Goldberg, Ken and Roeder, Theresa and Gupta, Dhruv and Perkins, Chris},
  title = {{Eigentaste}: A Constant Time Collaborative Filtering Algorithm},
  journal = {Information Retrieval},
  volume = {4},
  number = {2},
  pages = {133--151},
  year = {2001},
  doi = {10.1023/A:1011419012209}
}

@misc{esci,
  author = {Reddy, Chandan K. and M{\`a}rquez, Llu{\'i}s and Valero, Fran and Rao, Nikhil and
    Zaragoza, Hugo and Bandyopadhyay, Sambaran and Biswas, Arnab and Xing, Anlu and Subbian, Karthik},
  title = {Shopping Queries Dataset: A Large-Scale {ESCI} Benchmark for Improving Product Search},
  howpublished = {arXiv preprint arXiv:2206.06588},
  year = {2022},
  doi = {10.48550/arXiv.2206.06588}
}

@misc{tribler,
  author = {Gregoriadis, Marcel and Stokkink, Quinten},
  title = {{Tribler} Learning-to-Rank Dataset},
  year = {2025},
  howpublished = {4TU.ResearchData},
  doi = {10.4121/17091504-6005-4AE0-8A30-468675F09D3C}
}

@inproceedings{amazon,
  author = {Hou, Yupeng and Li, Jiacheng and Fu, Xiangjun and He, Zhankui and Yan, An and Chen, Xiusi and McAuley, Julian},
  title = {Bridging Language and Items for Retrieval and Recommendation: Benchmarking {LLMs} as Semantic Encoders},
  booktitle = {Proceedings of the 64th Annual Meeting of the Association for Computational Linguistics (Volume 1: Long Papers)},
  publisher = {Association for Computational Linguistics},
  year = {2026},
  pages = {3251--3265},
  doi = {10.18653/v1/2026.acl-long.147}
}

@misc{letor,
  author = {Qin, Tao and Liu, Tie-Yan},
  title = {Introducing {LETOR} 4.0 Datasets},
  howpublished = {arXiv preprint arXiv:1306.2597},
  year = {2013},
  doi = {10.48550/arXiv.1306.2597}
}

@inproceedings{kuairec,
  author = {Gao, Chongming and Li, Shijun and Lei, Wenqiang and Chen, Jiawei and Li, Biao and Jiang, Peng and He, Xiangnan and Mao, Jiaxin and Chua, Tat-Seng},
  title = {{KuaiRec}: A Fully-Observed Dataset and Insights for Evaluating Recommender Systems},
  booktitle = {Proceedings of the 31st ACM International Conference on Information \& Knowledge Management},
  publisher = {Association for Computing Machinery},
  address = {New York, NY, USA},
  year = {2022},
  pages = {540--550},
  doi = {10.1145/3511808.3557220}
}

@inproceedings{yahoo,
  author = {Chapelle, Olivier and Chang, Yi},
  title = {{Yahoo!} Learning to Rank Challenge Overview},
  booktitle = {Proceedings of the Learning to Rank Challenge},
  series = {Proceedings of Machine Learning Research},
  volume = {14},
  year = {2011},
  pages = {1--24},
  publisher = {PMLR},
  url = {https://proceedings.mlr.press/v14/chapelle11a.html}
}

@inproceedings{lightgbm,
  author = {Ke, Guolin and Meng, Qi and Finley, Thomas and Wang, Taifeng and Chen, Wei and Ma, Weidong and Ye, Qiwei and Liu, Tie-Yan},
  title = {{LightGBM}: A Highly Efficient Gradient Boosting Decision Tree},
  booktitle = {Advances in Neural Information Processing Systems},
  volume = {30},
  year = {2017},
  pages = {3146--3154},
  url = {https://papers.nips.cc/paper/2017/hash/6449f44a102fde848669bdd9eb6b76fa-Abstract.html}
}

@inproceedings{catboost,
  author = {Prokhorenkova, Liudmila and Gusev, Gleb and Vorobev, Aleksandr and
    Dorogush, Anna Veronika and Gulin, Andrey},
  title = {{CatBoost}: Unbiased Boosting with Categorical Features},
  booktitle = {Advances in Neural Information Processing Systems},
  volume = {31},
  pages = {6639--6649},
  year = {2018},
  publisher = {Curran Associates, Inc.},
  url = {https://proceedings.neurips.cc/paper/2018/hash/14491b756b3a51daac41c24863285549-Abstract.html}
}

@inproceedings{yetirank,
  author = {Gulin, Andrey and Kuralenok, Igor and Pavlov, Dimitry},
  title = {Winning the Transfer Learning Track of {Yahoo!}'s Learning to Rank Challenge with {YetiRank}},
  booktitle = {Proceedings of the Learning to Rank Challenge},
  series = {Proceedings of Machine Learning Research},
  volume = {14},
  pages = {63--76},
  year = {2011},
  publisher = {PMLR},
  url = {https://proceedings.mlr.press/v14/gulin11a.html}
}

@inproceedings{xgboost,
  author = {Chen, Tianqi and Guestrin, Carlos},
  title = {{XGBoost}: A Scalable Tree Boosting System},
  booktitle = {Proceedings of the 22nd ACM SIGKDD International Conference on Knowledge Discovery and Data Mining},
  publisher = {Association for Computing Machinery},
  address = {New York, NY, USA},
  pages = {785--794},
  year = {2016},
  doi = {10.1145/2939672.2939785}
}

@article{ndcg,
  author = {J{\"a}rvelin, Kalervo and Kek{\"a}l{\"a}inen, Jaana},
  title = {Cumulated Gain-Based Evaluation of {IR} Techniques},
  journal = {ACM Transactions on Information Systems},
  volume = {20},
  number = {4},
  pages = {422--446},
  year = {2002},
  doi = {10.1145/582415.582418}
}

@techreport{lambda,
  author = {Burges, Chris J. C.},
  title = {From {RankNet} to {LambdaRank} to {LambdaMART}: An Overview},
  institution = {Microsoft Research},
  number = {MSR-TR-2010-82},
  year = {2010},
  url = {https://www.microsoft.com/en-us/research/publication/from-ranknet-to-lambdarank-to-lambdamart-an-overview/}
}

@book{liu2011,
  author = {Liu, Tie-Yan},
  title = {Learning to Rank for Information Retrieval},
  publisher = {Springer},
  address = {Berlin, Heidelberg},
  year = {2011},
  doi = {10.1007/978-3-642-14267-3}
}

@article{cover2022,
  author = {Silva, Rodrigo M. and Gomes, Guilherme C. M. and Alvim, M{\'a}rio S. and Gon{\c{c}}alves, Marcos A.},
  title = {How to Build High Quality {L2R} Training Data: Unsupervised Compression-Based Selective Sampling for Learning to Rank},
  journal = {Information Sciences},
  volume = {601},
  pages = {90--113},
  year = {2022},
  doi = {10.1016/j.ins.2022.04.012}
}

@inproceedings{selgb2018,
  author = {Lucchese, Claudio and Nardini, Franco Maria and Perego, Raffaele and Orlando, Salvatore and Trani, Salvatore},
  title = {Selective Gradient Boosting for Effective Learning to Rank},
  booktitle = {Proceedings of the 41st International ACM SIGIR Conference on Research and Development in Information Retrieval},
  publisher = {Association for Computing Machinery},
  address = {New York, NY, USA},
  pages = {155--164},
  year = {2018},
  doi = {10.1145/3209978.3210048}
}

@inproceedings{highlow2023,
  author = {Lucchese, Claudio and Marcuzzi, Federico and Orlando, Salvatore},
  title = {On the Effect of Low-Ranked Documents: A New Sampling Function for Selective Gradient Boosting},
  booktitle = {Proceedings of the 38th ACM/SIGAPP Symposium on Applied Computing},
  publisher = {Association for Computing Machinery},
  address = {New York, NY, USA},
  pages = {646--652},
  year = {2023},
  doi = {10.1145/3555776.3577597}
}

@inproceedings{localpfn,
  author = {Thomas, Valentin and Ma, Junwei and Hosseinzadeh, Rasa and Golestan, Keyvan and Yu, Guangwei and Volkovs, Maksims and Caterini, Anthony},
  title = {Retrieval \& Fine-Tuning for In-Context Tabular Models},
  booktitle = {Advances in Neural Information Processing Systems},
  volume = {37},
  pages = {108439--108467},
  publisher = {Neural Information Processing Systems Foundation},
  year = {2024},
  doi = {10.52202/079017-3442},
  url = {https://proceedings.neurips.cc/paper_files/paper/2024/hash/c40daf14d7a6469e65116507c21faeb7-Abstract-Conference.html}
}

@inproceedings{tunetables,
  author = {Feuer, Benjamin and Schirrmeister, Robin Tibor and Cherepanova, Valeriia and Hegde, Chinmay and Hutter, Frank and Goldblum, Micah and Cohen, Niv and White, Colin},
  title = {{TuneTables}: Context Optimization for Scalable Prior-Data Fitted Networks},
  booktitle = {Advances in Neural Information Processing Systems},
  volume = {37},
  pages = {83430--83464},
  publisher = {Neural Information Processing Systems Foundation},
  year = {2024},
  doi = {10.52202/079017-2654},
  url = {https://proceedings.neurips.cc/paper_files/paper/2024/hash/97dc07f1253ab33ee514f395a82fa7cc-Abstract-Conference.html}
}

@inproceedings{tabm,
  author = {Gorishniy, Yury and Kotelnikov, Akim and Babenko, Artem},
  title = {{TabM}: Advancing Tabular Deep Learning with Parameter-Efficient Ensembling},
  booktitle = {The Thirteenth International Conference on Learning Representations},
  publisher = {OpenReview.net},
  address = {Singapore},
  year = {2025},
  url = {https://openreview.net/forum?id=Sd4wYYOhmY}
}

@misc{limix,
  author = {Xingxuan Zhang and Gang Ren and Han Yu and Hao Yuan and Hui Wang and Jiansheng Li and Jiayun Wu and Lang Mo and Li Mao and Mingchao Hao and Ningbo Dai and Renzhe Xu and Shuyang Li and Tianyang Zhang and Yue He and Yuanrui Wang and Yunjia Zhang and Zijing Xu and Dongzhe Li and Fang Gao and Hao Zou and Jiandong Liu and Jiashuo Liu and Jiawei Xu and Kaijie Cheng and Kehan Li and Linjun Zhou and Qing Li and Shaohua Fan and Xiaoyu Lin and Xinyan Han and Xuanyue Li and Yan Lu and Yuan Xue and Yuanyuan Jiang and Zimu Wang and Zhenlei Wang and Peng Cui},
  title = {{LimiX}: Unleashing Structured-Data Modeling Capability for Generalist Intelligence},
  howpublished = {arXiv:2509.03505},
  year = {2025},
  doi = {10.48550/arXiv.2509.03505}
}

@misc{limix2,
  author = {Xingxuan Zhang and Gang Ren and Hao Yuan and Hao Zou and Hongze Tan and Hui Wang and Jianhao Song and Jiansheng Li and Jiayao Zhang and Jinghan Zhang and Kaifang Li and Lang Mo and Li Mao and Mingchao Hao and Nuo Xu and Rui Ding and Ruiji Zhang and Shuyang Li and Siyu Mei and Tianyang Zhang and Weiyang Mu and Yancheng Dong and Yongxian Wei and Yuan Xue and Yuanrui Wang and Yue He and Zijia Yang and Ziyun Li and Dongzhe Li and Fuqiang Wang and Jiandong Liu and Jiawei Chen and Jiaxin Du and Kaijie Cheng and Kehan Li and Lei Sun and Linjun Zhou and Ningbo Dai and Qi Wang and Renzhe Xu and Shaoxing Du and Shumeng Yang and Wang Lu and Wenjing Chu and Xiannan Huang and Xiaoyu Lin and Xing Ai and Xinyan Han and Xuanyue Li and Xuanyue Su and Xukun Zhang and Yan Lu and Yaxin Zhang and Yi Qin and Yifei Huang and Yihan Xu and Yongle Lv and Yuanyuan Jiang and Yushan Han and Peng Cui},
  title = {{LimiX-2}: A Contextual Mechanism Network Towards General Structured-Data Intelligence},
  howpublished = {arXiv:2609.17488},
  year = {2026},
  doi = {10.48550/arXiv.2609.17488}
}

@inproceedings{xu2025mixture,
  title={Mixture of In-Context Prompters for Tabular {PFNs}},
  author={Xu, Derek and Cirit, Olcay and Asadi, Reza and Sun, Yizhou and Wang, Wei},
  booktitle={International Conference on Learning Representations},
  volume={2025},
  pages={24630--24665},
  year={2025}
}

@inproceedings{ranknet,
  author = {Burges, Chris and Shaked, Tal and Renshaw, Erin and Lazier, Ari and Deeds, Matt and Hamilton, Nicole and Hullender, Greg},
  title = {Learning to Rank Using Gradient Descent},
  booktitle = {Proceedings of the 22nd International Conference on Machine Learning},
  pages = {89--96},
  year = {2005},
  doi = {10.1145/1102351.1102363}
}

@misc{kumotabular,
  author = {Qu, Jingang and Hudovernik, Valter and Jurkovi{\v{c}}, Martin and Lorenz, Cedric and
    Holzm{\"u}ller, David and Lopez, Federico and Gordeev, Dmitry and Nitta, Akihiro and
    Bendias, Ramona and Wong, Ardrian and Jain, Vedaant and Kothapalli, Vignesh and
    Titericz Junior, Gilberto and Leskovec, Jure and Fey, Matthias},
  title = {{NVIDIA Kumo Tabular}: Pushing the Accuracy-Efficiency Frontier for Tabular Prediction},
  howpublished = {arXiv:2611.23001},
  year = {2026},
  doi = {10.48550/arXiv.2611.23001}
}

@misc{kumorfm2,
  author = {Hudovernik, Valter and L{\'o}pez, Federico and Kocijan, Vid and Nitta, Akihiro and
    Lenssen, Jan Eric and Leskovec, Jure and Fey, Matthias},
  title = {{KumoRFM-2}: Scaling Foundation Models for Relational Learning},
  howpublished = {arXiv:2604.12596},
  year = {2026},
  doi = {10.48550/arXiv.2604.12596}
}
\bibliographystyle{icml2026}

\newpage
\appendix
\onecolumn
\renewcommand{\thetable}{\thesection.\arabic{table}}
\renewcommand{\thefigure}{\thesection.\arabic{figure}}
\section{Analysis of Compression, Locality, and Reuse}
\label{app:proofs}
\setcounter{table}{0}\setcounter{figure}{0}

\subsection{Anchor-quota feasibility and uniform-sampling risk}

For a mixed-grade list $q$ of length $n_q$ assigned $b_q$ slots, let $a_q$ and $m_q$ denote the counts of maximum- and minimum-grade candidates, respectively, and let $\ell_q=n_q-a_q$. Anchored Compression retains
\begin{equation}
 p_q=\min\{a_q,\max(1,\lfloor b_q/3\rfloor,b_q-\ell_q)\}
 \label{eq:anchors}
\end{equation}
top-grade candidates and one minimum-grade candidate, filling the remaining $b_q-p_q-1$ slots uniformly without replacement from the unused lower-grade candidates.

\begin{proof}[Feasibility and miss-probability derivation]
If $b_q=n_q$, all grades survive. Otherwise, a mixed list satisfies $a_q,m_q,\ell_q\ge1$. For $b_q\ge2$, each of $1$, $\lfloor b_q/3\rfloor$, and $b_q-\ell_q$ is at most $b_q-1$. Hence Eq.~\eqref{eq:anchors} assigns $1\le p_q\le b_q-1$ top items. Since $b_q-\ell_q\le p_q\le a_q$, we also have $0\le b_q-p_q-1\le\ell_q-1$, leaving room for one minimum-grade item and enough unused lower-grade items to fill all remaining slots. The retained range therefore equals $\max_i y_{qi}-\min_i y_{qi}$.

For uniform sampling without replacement, $\binom{n_q-a_q}{b_q}$ of the $\binom{n_q}{b_q}$ equally likely subsets contain no maximum. When $a_q=1$, this simplifies to $1-b_q/n_q$. By inclusion--exclusion, the probability of losing at least one extreme is
\[
 \Pr(\text{smaller range})=
 \frac{\binom{n_q-a_q}{b_q}+\binom{n_q-m_q}{b_q}
       -\binom{n_q-a_q-m_q}{b_q}}{\binom{n_q}{b_q}},
\]
where the last term counts subsets missing both extremes.
\end{proof}

\subsection{Locality and the number of representative lists}

\begin{proof}[Proof of Proposition~\ref{prop:bias-variance}]
Fix the partition, query vectors and candidate features. Let $\mathcal V_c$ be the $Q_c$ query indices in cluster $c$, with $\bar\eta_c=Q_c^{-1}\sum_{q\in\mathcal V_c}\eta_q$ and $\mu_c=Q_c^{-1}\sum_{q\in\mathcal V_c}u_q$. The assumption $\mathbb E[\hat\eta_c]=\bar\eta_c$ makes the expected cross term vanish. Thus
\[
 \mathbb E[(\hat\eta_c-\eta_q)^2]
 =\operatorname{Var}(\hat\eta_c)+(\bar\eta_c-\eta_q)^2.
\]
Using the pairwise identity for deviations around the mean twice, we obtain
\begin{align*}
 \sum_{q\in\mathcal V_c}(\eta_q-\bar\eta_c)^2
 &=\frac{1}{2Q_c}\sum_{q,j\in\mathcal V_c}(\eta_q-\eta_j)^2\\
 &\le\frac{L^2}{2Q_c}\sum_{q,j\in\mathcal V_c}\|u_q-u_j\|^2
 =L^2\sum_{q\in\mathcal V_c}\|u_q-\mu_c\|^2.
\end{align*}
Summing over clusters, dividing by $Q$ and substituting the variance assumption proves Eq.~\eqref{eq:bv-bound}.
\end{proof}

For example, if each representative list uses $\bar b$ rows, $m_c=\min\{Q_c,\lfloor B/\bar b\rfloor\}$, so splitting further once $Q_c$ falls below $\lfloor B/\bar b\rfloor$ shrinks the effective sample per cluster. Due to variations in task heterogeneity and effective cluster sizes across domains and budgets, we select $C^\star$ adaptively on validation lists.

\subsection{When does a prepared context save time?}

\begin{proof}[Proof of Proposition~\ref{prop:amortization}]
For a sequence of $T$ requests, method $j$ costs $K_j+\sum_{i=1}^T t_{ji}$. Subtracting the TFM-Rank total from the Vos total gives Eq.~\eqref{eq:savings} with $t_j=T^{-1}\sum_i t_{ji}$. For constant mean costs and $t_V>t_R$, the first positive integer with strictly lower TFM-Rank cost is $\max\{1,\lfloor(K_R-K_V)/(t_V-t_R)\rfloor+1\}$.
\end{proof}

\section{Benchmarks, Baselines, and Experimental Protocol}
\label{app:setup}
\setcounter{table}{0}\setcounter{figure}{0}

\subsection{Candidate lists and data splits}

All main comparisons use the eight tasks in Table~\ref{tab:panels} and budgets $B\in\{128,256,512,1{,}024,2{,}048,4{,}096,8{,}192\}$. Each draw includes 2,000 historical queries on MSLR-WEB30K Fold~1, Yahoo! Set~1, and the full Istella benchmark. We shuffle candidates independently of their grades and retain up to 40 per list.

\begin{table}[htbp]
\caption{The eight primary tasks. History rows are averaged over three draws. Eligible tests count lists with positive ideal gain among 160 test queries.}
\label{tab:panels}
\vskip 0.06in
\centering\tstyle
\begin{tabular}{lrrrr}
\toprule
 & & \multicolumn{2}{c}{Support pool} & Eligible \\
\cmidrule(lr){3-4}
Task & Features & Queries & Rows & tests \\
\midrule
MSLR-WEB30K & 136 & 2,000 & 77,957 & 159 \\
Yahoo! Set 1 & 700 & 2,000 & 52,706 & 159 \\
Istella & 220 & 2,000 & 79,880 & 117 \\
ESCI US & 63 & 5,000 & 100,254 & 160 \\
ESCI Spain & 63 & 3,000 & 81,336 & 160 \\
ESCI Japan & 63 & 3,000 & 84,577 & 160 \\
\midrule
MovieLens 1M & 58 & 3,000 & 108,149 & 160 \\
Jester & 102 & 5,000 & 191,484 & 160 \\
\bottomrule
\end{tabular}
\end{table}

\paragraph{Web and product search.}
We use the provided features for MSLR-WEB30K Fold~1~\citep{mslr}, Yahoo! Set~1~\citep{yahoo}, and Istella~\citep{istella}. We thank Istella SpA for providing the Istella LETOR dataset. We keep lists of at least ten candidates. We use the official train and test splits and reserve validation queries from training on Istella. On Istella we clip feature magnitudes at $10^6$. For Amazon ESCI~\citep{esci}, we keep distinct normalized queries with at least ten products in the ranking subset. We hold validation queries out of training. Exact, Substitute, Complement, and Irrelevant receive grades 3, 2, 1, and 0. ESCI uses lexical features including BM25, token and character overlap, length, numerical matches, brand, and color. We compute document frequencies on unlabeled training text and omit display position.

\paragraph{Recommendation.}
For MovieLens~1M~\citep{movielens}, the first five ratings define each user's profile. We rank observed movies rated strictly after the fifth timestamp, using genre, release year, title length, and the user's genre affinities. The grade is the rating minus one. On Jester~\citep{jester}, ten fixed joke ratings define a profile. We encode candidate jokes by identity and discretize ratings at $-6,-2,2,6$. Users are disjoint across splits for both datasets.

\paragraph{Validation and test isolation.}
For each history draw, the historical pool, validation lists, and test lists are disjoint. Test queries never enter model selection.

\subsection{From a list to a score}

\paragraph{Routing features.}
For the web and ESCI tasks, we remove redundant columns whose Spearman correlation exceeds $0.95$ on historical rows and apply $\operatorname{sign}(x)\log(1+|x|)$ before averaging. On the remaining tasks, we standardize the query means using historical statistics. We L2-normalize the resulting nonzero query vectors and retain the lowest-distortion solution from ten $k$-means restarts.

\paragraph{Backbones and representations.}
TabPFN-2.6 and TabPFN-3 use the expected grade under their predicted class probabilities. TabPFN-3.5 and TabICLv2 use regression. We use four estimators and seed 42. For LimiX-16M~\citep{limix} and LimiX-2~\citep{limix2}, we use the first four official regression pipelines without retrieval (checkpoints 16M and 2-1016, respectively). We take the input to the backbone's output projection for each candidate and average across the four estimators or pipelines. All candidates in a routed list use the same history. TabPFN supports cached fitted states. For TabICLv2, we reuse the fitted predictor. LimiX reuses the selected example table and processes routed candidates in batches.

\paragraph{Adapter training.}
After extracting representations with the query exclusions in Section~\ref{sec:method-adapter}, we standardize each hidden coordinate using eligible training rows and clip values to $[-6,6]$. The factor $\tau$ in Eq.~\eqref{eq:score} is the standard deviation of eligible training grades. We sample 64 mixed-grade lists per step, optimize all strictly ordered pairs within each list using AdamW (learning rate $0.0015$, weight decay $0.01$, gradient-norm clip $1.0$), and select the best validation checkpoint among steps 16, 48, and 128.

\paragraph{Swap weights.}
For grade $y$, let $G(y)=2^y-1$ and let $D(r)=\mathbf 1\{r\le10\}/\log_2(1+r)$. For current ranks $r_i$ and $r_j$ in list $q$,
\[
 w_{qij}=\frac{|G(y_{qi})-G(y_{qj})|\,|D(r_i)-D(r_j)|}{\operatorname{IDCG@10}_q}.
\]
The weights are zero when both ranks exceed ten and are held fixed during each gradient step.

\subsection{Comparators and timing}

\paragraph{Query retrieval and random contexts.}
Vos refers to the per-query selection strategy of \citet{vos2026}. For a fixed $B$-row budget, we order historical lists by cosine similarity to the incoming list, include complete lists in sequence, and truncate only the last as needed. We use BM25 order at the boundary when its column is identified and the grade-independent shuffled order otherwise. Vos and the other strategies in Figure~\ref{fig:crossbackbone} always use the backbone named in the panel. Random selection takes $B$ rows uniformly from the same pool and shares the context across test queries.

\paragraph{MixturePFN.}
We adapt the instance-level routing and fine-tuning of \citet{xu2025mixture} to TabPFN-3.5 regression. Each candidate routes to the nearest of $\lceil\gamma N/B\rceil$ centers fitted to $N$ historical rows. Validation selects $\gamma\in\{1,5\}$. As with TFM-Rank, each budget is timed as an independent deployment that includes training its shared rank-16 adapter on nearest-neighbor samples.

\paragraph{Kumo.}
Kumo Tabular Large~\citep{kumotabular} uses candidate features directly. Kumo-Relational v1.0.1~\citep{kumorfm2} links each candidate to its query's feature centroid in one hop. Both classifiers use the same $B$ uniformly sampled rows and rank by expected grade (four estimators, seed~42).

\paragraph{Supervised baselines.}
For GBDT we tune CatBoost YetiRank and QuerySoftMax~\citep{catboost,yetirank}, LightGBM LambdaMART~\citep{lightgbm,lambda}, and XGBoost LambdaMART~\citep{xgboost}. We search depths 4, 6, and 8 (7, 15, and 31 leaves for LightGBM), eight iteration counts spanning 15--500, and four ways to obtain $B$ rows. These sample rows uniformly, pack shuffled lists with the last list truncated, sample uniformly within balanced list quotas, or use grade anchors. GBDT selects across objectives on validation data. Each named tree ranker selects within its own objective.

The fixed baselines in Table~\ref{tab:overview} share the uniformly sampled rows. Random Forest, Extra Trees, HistGB, and the three fixed XGBoost variants use 100 trees or rounds. Ridge ($\alpha=1$), five-nearest neighbors, RBF support vector regression, and an MLP with 100 ReLU units use standardized features. The MLP trains with Adam for up to 1,000 epochs. TabM~\citep{tabm} uses 32 ensemble members and two 256-unit blocks for 40 epochs.

\paragraph{Which costs enter each measurement?}
Figure~\ref{fig:inputrank} starts from prepared candidate tables and includes selecting and gathering rows, building contexts, fitting, routing, predicting and sorting. For TFM-Rank the timer includes generating historical representations, including the two training folds, and optimizing the adapter through the selected step. The reported cost corresponds to building and serving a chosen configuration, excluding validation selection for all methods. Figure~\ref{fig:crossbackbone} uses the model portion, excluding selection, routing, and final sorting. Each point first takes the median time over three draws within each task, then the median across the eight tasks. Table~\ref{tab:overview} averages those times over seven budgets, and quality uses arithmetic means throughout.

\paragraph{Hardware for the comparisons.}
We use one NVIDIA RTX~4090 for the TFMs (including both Kumo models), TabM, XGBoost, CatBoost, cuML Ridge, nearest neighbors, support vector regression, Random Forest, and the PyTorch MLP. LightGBM builds histograms on the GPU via OpenCL and scores on the CPU, while Extra Trees and HistGB run on two CPU threads.

\begin{table}[htbp]
\caption{The 28 configurations in Figure~\ref{fig:inputrank}. The seven budgets receive equal weight. Time covers 160 requests, including adapter training for TFM-Rank and MixturePFN. Standalone backbone names indicate uniformly sampled contexts. Bold marks the highest score or shortest time at the displayed precision.}
\label{tab:overview}
\vskip 0.06in
\centering\footnotesize\setlength{\tabcolsep}{3.7pt}\renewcommand{\arraystretch}{1.08}
\begin{tabular*}{\linewidth}{@{\extracolsep{\fill}}l*{9}{r}}
\toprule
& \multicolumn{7}{c}{NDCG@10 by context budget (rows)} & \multicolumn{2}{c}{Seven-budget mean} \\
\cmidrule(lr){2-8}\cmidrule(lr){9-10}
Method & 128 & 256 & 512 & 1,024 & 2,048 & 4,096 & 8,192 & NDCG@10 & Time (s) \\
\midrule
Ridge & 0.5639 & 0.5826 & 0.5946 & 0.6353 & 0.6553 & 0.6684 & 0.6800 & 0.6257 & 0.022 \\
k-NN & 0.5581 & 0.5694 & 0.5737 & 0.5855 & 0.5970 & 0.5981 & 0.6086 & 0.5843 & \textbf{0.019} \\
SVR & 0.5851 & 0.5995 & 0.6113 & 0.6317 & 0.6520 & 0.6622 & 0.6739 & 0.6308 & 0.039 \\
MLP & 0.5633 & 0.5768 & 0.5771 & 0.5976 & 0.6175 & 0.6309 & 0.6416 & 0.6007 & 4.649 \\
Random Forest & 0.5878 & 0.6059 & 0.6233 & 0.6397 & 0.6575 & 0.6684 & 0.6767 & 0.6371 & 0.620 \\
Extra Trees & 0.5889 & 0.6069 & 0.6189 & 0.6301 & 0.6499 & 0.6575 & 0.6716 & 0.6320 & 0.804 \\
HistGB & 0.5849 & 0.5923 & 0.6083 & 0.6280 & 0.6566 & 0.6782 & 0.6922 & 0.6344 & 0.228 \\
XGB Classifier & 0.5891 & 0.6087 & 0.6240 & 0.6446 & 0.6639 & 0.6768 & 0.6893 & 0.6424 & 0.345 \\
XGB Regressor & 0.5600 & 0.5815 & 0.6016 & 0.6168 & 0.6295 & 0.6414 & 0.6580 & 0.6127 & 0.126 \\
XGB Pairwise & 0.5026 & 0.5136 & 0.5357 & 0.5824 & 0.6318 & 0.6540 & 0.6727 & 0.5847 & 0.114 \\
XGB LambdaMART & 0.6245 & 0.6490 & 0.6605 & 0.6732 & 0.6838 & 0.6978 & 0.7141 & 0.6718 & 0.246 \\
LightGBM & 0.6203 & 0.6308 & 0.6473 & 0.6724 & 0.6885 & 0.7004 & 0.7166 & 0.6681 & 0.391 \\
CatBoost YetiRank & 0.6418 & 0.6600 & 0.6680 & 0.6782 & 0.6903 & 0.7021 & 0.7136 & 0.6791 & 0.691 \\
CatBoost QuerySoftMax & 0.6311 & 0.6498 & 0.6654 & 0.6743 & 0.6871 & 0.7001 & 0.7175 & 0.6750 & 1.706 \\
GBDT & 0.6407 & 0.6539 & 0.6666 & 0.6778 & 0.6907 & 0.7044 & 0.7193 & 0.6790 & 0.812 \\
TabM & 0.5841 & 0.6075 & 0.6194 & 0.6386 & 0.6585 & 0.6697 & 0.6908 & 0.6384 & 1.483 \\
LimiX-16M & 0.5962 & 0.6176 & 0.6335 & 0.6608 & 0.6854 & 0.6963 & 0.7036 & 0.6562 & 2.941 \\
LimiX-2 & 0.5762 & 0.6302 & 0.6612 & 0.6675 & 0.6888 & 0.6829 & 0.7128 & 0.6599 & 15.421 \\
TabPFN-2.6 & 0.6166 & 0.6440 & 0.6683 & 0.6843 & 0.6972 & 0.7099 & 0.7206 & 0.6773 & 1.679 \\
TabPFN-3 & 0.6239 & 0.6487 & 0.6626 & 0.6773 & 0.6918 & 0.7021 & 0.7124 & 0.6741 & 0.883 \\
TabPFN-3.5 & 0.6192 & 0.6460 & 0.6610 & 0.6821 & 0.6960 & 0.7087 & 0.7217 & 0.6764 & 2.278 \\
TabICLv2 & 0.6142 & 0.6424 & 0.6584 & 0.6798 & 0.6924 & 0.7021 & 0.7082 & 0.6711 & 2.068 \\
Kumo-Relational & 0.5459 & 0.5522 & 0.5959 & 0.6155 & 0.6305 & 0.6407 & 0.6498 & 0.6044 & 0.796 \\
Kumo Tabular Large & 0.6205 & 0.6496 & 0.6682 & 0.6883 & 0.7065 & 0.7177 & 0.7300 & 0.6830 & 1.142 \\
Vos & 0.6410 & 0.6639 & 0.6784 & 0.6940 & 0.7091 & 0.7194 & 0.7268 & 0.6904 & 138.264 \\
MixturePFN & 0.6793 & 0.6923 & 0.7039 & 0.7141 & 0.7211 & 0.7252 & 0.7275 & 0.7091 & 103.115 \\
\midrule
TFM-Rank Lite & 0.6708 & 0.6853 & 0.6994 & 0.7090 & 0.7243 & \textbf{0.7323} & \textbf{0.7363} & 0.7082 & 2.842 \\
\textbf{TFM-Rank} & \textbf{0.6951} & \textbf{0.6992} & \textbf{0.7111} & \textbf{0.7169} & \textbf{0.7263} & 0.7320 & \textbf{0.7363} & \textbf{0.7167} & 18.846 \\
\bottomrule
\end{tabular*}
\end{table}

\clearpage
\section{Additional Results}
\label{app:results}
\setcounter{table}{0}\setcounter{figure}{0}

\subsection{Which historical rows supervise the ranking function?}
\label{app:supervision}

The adaptation ablations in Table~\ref{tab:ablate} hold the deployed contexts, cluster counts, and test routes fixed across all six columns (Full module and the five adaptation columns). We mark a candidate as cached if it occurs in the union of the $C^\star$ deployment contexts. A candidate omitted from an otherwise represented list counts as uncached. The mask applies to adapter training targets only. The TFM still sees its usual local reference examples, with the target query excluded during training. After masking, we keep lists with two or more distinct grades and form pairs only within those lists. A cached item can thus be an example for a different list and a training target when its own list is excluded from the context.

With all eligible rows, the pointwise control uses the mean squared error on scaled grades within each list. The per-cluster control fits separate bottlenecks for the different routes, with the same pairwise objective and step choices. It reduces to the shared (Pairwise) adapter when $C^\star=1$. The shared adapter matches the per-cluster variant (71.67 vs.\ 71.72) while maintaining a single compact parameter set independent of the cluster count $C^\star$.

\subsection{Backbone and baseline comparisons}
\begin{figure}[!htbp]
\centering
\includegraphics[width=0.62\textwidth]{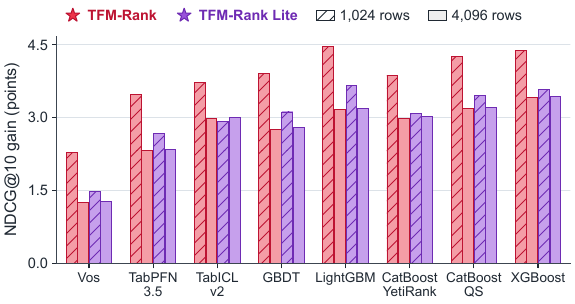}
\caption{NDCG@10 of each TFM-Rank variant minus the named baseline in points on the primary suite. Hatched bars use 1,024 rows and solid bars use 4,096.}
\label{fig:objectives}
\end{figure}

Table~\ref{tab:crossbackbone} compares policies within each backbone. Model time excludes context selection, routing, and sorting, which are included in Table~\ref{tab:overview}. Figure~\ref{fig:objectives} compares the two variants with individual baselines.

\begin{table}[htbp]
\caption{Results for Figure~\ref{fig:crossbackbone} averaged over seven budgets. Model time covers fitting, adapter training where applicable, and prediction for 160 queries on an RTX~4090. Speedup is reported relative to Vos, with bold marking the highest mean NDCG@10 per row.}
\label{tab:crossbackbone}
\vskip 0.06in
\centering\footnotesize\setlength{\tabcolsep}{1.7pt}\renewcommand{\arraystretch}{1.11}
\begin{tabular*}{\linewidth}{@{\extracolsep{\fill}}l*{10}{r}@{}}
\toprule
 & \multicolumn{4}{c}{Mean NDCG@10 $\uparrow$} & \multicolumn{4}{c}{Time (s) $\downarrow$} & \multicolumn{2}{c}{Speedup vs.\ Vos} \\
\cmidrule(lr){2-5}\cmidrule(lr){6-9}\cmidrule(lr){10-11}
Backbone & TFM-Rank & Lite & Vos & Random & TFM-Rank & Lite & Vos & Random & TFM-Rank & Lite \\
\midrule
TabPFN-2.6 & \textbf{0.7083} & 0.7050 & 0.6900 & 0.6773 & 26.29 & 3.10 & 134.66 & 1.68 & $5.1\times$ & $43.4\times$ \\
TabPFN-3 & \textbf{0.7103} & 0.7022 & 0.6761 & 0.6741 & 11.88 & 1.52 & 65.88 & 0.88 & $5.5\times$ & $43.3\times$ \\
TabPFN-3.5 & \textbf{0.7167} & 0.7082 & 0.6904 & 0.6764 & 18.35 & 2.47 & 137.82 & 2.28 & $7.5\times$ & $55.7\times$ \\
TabICLv2 & \textbf{0.7105} & 0.7015 & 0.6833 & 0.6711 & 37.79 & 3.49 & 177.22 & 2.07 & $4.7\times$ & $50.8\times$ \\
LimiX-16M & \textbf{0.7057} & 0.6939 & 0.6768 & 0.6562 & 76.46 & 4.58 & 157.85 & 2.94 & $2.1\times$ & $34.5\times$ \\
LimiX-2 & \textbf{0.7138} & 0.7107 & 0.6806 & 0.6599 & 339.02 & 24.18 & 745.08 & 15.42 & $2.2\times$ & $30.8\times$ \\
\midrule
\textbf{Mean} & \textbf{0.7109} & 0.7036 & 0.6829 & 0.6692 & 84.97 & 6.56 & 236.42 & 4.21 & $2.8\times$ & $36.1\times$ \\
\bottomrule
\end{tabular*}
\end{table}

\subsection{Inference efficiency, latency, and workload capacity}
\label{app:serving}

\paragraph{Inference time.}
For Figure~\ref{fig:efficiency}a, we serve 16 consecutive MSLR-WEB30K queries and average elapsed inference time across the three history draws, charging retrieval, context fitting, prediction, and sorting on the request path. At 8,192 rows, the mean Vos cost comprises 33.42\,s of fitting, 0.58\,s of scoring, and 0.03\,s of retrieval. In a separate 32-request MSLR-WEB30K replay at $B=2{,}048$ including setup, $\Delta(T)$ first became positive at requests $(26,26,27)$ for TFM-Rank and $(5,4,4)$ for Lite (seeds 17, 29, and 43, respectively).

\paragraph{Single-request measurements.}
Table~\ref{tab:service} uses MSLR-WEB30K, Yahoo! Set~1, MQ2008~\citep{letor}, Tribler~\citep{tribler}, MovieLens~100K, Amazon Video Games~\citep{amazon}, and KuaiRec~\citep{kuairec}. These serving workloads use fixed task-specific budgets $B$, with four contexts for the TFM-Rank variants. After warm-up requests, we time requests individually from routing to scoring, excluding final sorting, and record peak GPU tensor memory during serving.

\begin{table}[!htbp]
\caption{Single-request latency and peak GPU memory for Figure~\ref{fig:efficiency}b. All three methods condition on $B$ context rows per request. Peak memory is measured during warm serving.}
\label{tab:service}
\vskip 0.06in
\centering\footnotesize\setlength{\tabcolsep}{4pt}\renewcommand{\arraystretch}{1.11}
\begin{tabular*}{\linewidth}{@{\extracolsep{\fill}}l*{6}{r}@{}}
\toprule
 & & \multicolumn{3}{c}{Median latency (ms)} & \multicolumn{2}{c}{Peak GPU memory (GiB)} \\
\cmidrule(lr){3-5}\cmidrule(lr){6-7}
Task & $B$ & TFM-Rank & TFM-Rank Lite & Vos & TFM-Rank & Vos \\
\midrule
MSLR-WEB30K & 8,192 & 28.2 & 28.3 & 1,806.6 & 2.00 & 7.50 \\
Yahoo! Set 1 & 5,478 & 67.6 & 65.3 & 4,077.5 & 3.54 & 7.40 \\
MQ2008 & 3,389 & 26.7 & 23.9 & 742.1 & 1.19 & 3.38 \\
Tribler & 7,835 & 28.3 & 27.7 & 964.6 & 1.36 & 5.34 \\
MovieLens 100K & 6,836 & 38.7 & 38.3 & 1,098.6 & 1.43 & 7.22 \\
Amazon Games & 3,445 & 42.2 & 41.5 & 921.8 & 1.42 & 6.12 \\
KuaiRec & 10,000 & 51.0 & 50.4 & 2,095.6 & 1.82 & 7.51 \\
\bottomrule
\end{tabular*}
\end{table}

\paragraph{Workload capacity.}
We remove the 40-candidate cap on historical lists and increase the pool size along a fixed query order. Full TabPFN-3.5 puts all historical rows in one context. Both TFM-Rank variants use four contexts of 4,096 rows each, with only the selected rows occupying the deployment contexts; TFM-Rank streams adapter training batches to the GPU. For example, the complete Istella pool contains 7,293,178 candidate rows. Table~\ref{tab:capacity} distinguishes processing those rows from retaining examples of individual queries.

\begin{table}[!htbp]
\caption{Single-GPU capacity on an RTX~4090 in Figure~\ref{fig:efficiency}c. Both TFM-Rank variants process all available lists using four $4{,}096$-row contexts. Represented counts distinct queries in the selected contexts. Full TabPFN-3.5 uses all candidate rows. OOM marks the smallest tested history that exhausted GPU memory.}
\label{tab:capacity}
\vskip 0.06in
\centering\footnotesize\setlength{\tabcolsep}{3.7pt}\renewcommand{\arraystretch}{1.08}
\begin{tabular}{lrrrr}
\toprule
 & \multicolumn{2}{c}{Full TabPFN-3.5} & \multicolumn{2}{c}{TFM-Rank and TFM-Rank Lite} \\
\cmidrule(lr){2-3}\cmidrule(lr){4-5}
Dataset & Largest success & Smallest OOM & Processed & Represented \\
\midrule
Istella & 2,184 & 2,241 & 23,107 & 8,192 \\
MovieLens 1M & 4,396 & 4,568 & 5,779 & 5,779 \\
MSLR-WEB30K & 5,620 & 5,768 & 18,495 & 7,486 \\
Jester & 11,350 & 11,691 & 24,693 & 8,192 \\
Yahoo! Set 1 & 19,944 & None & 19,944 & 8,192 \\
\bottomrule
\end{tabular}
\end{table}

\subsection{Uncertainty in the component comparisons}
\label{app:ablate}
We average each test query's NDCG@10 over the seven row budgets and three draws before resampling. The same sampled query indices are used across all eight comparison columns. The intervals quantify test-query variability within the observed tasks.

\begin{table}[htbp]
\caption{Paired component ablations corresponding to the full module, context ablations, and Lite columns of Table~\ref{tab:ablate}. The upper panel shows NDCG@10 $\times100$ with percentage changes from TFM-Rank in parentheses. The lower panel reports paired gains in points with 95\% bootstrap confidence intervals (8,000 samples).}
\label{tab:ablation-ci}
\vskip 0.06in
\centering\footnotesize
\setlength{\tabcolsep}{0pt}
\renewcommand{\arraystretch}{1.22}
\newcommand{\ablwidth}{\dimexpr(\linewidth-68pt)/4-55pt-.1pt\relax}
\begin{tabular}{@{}m{68pt}*{4}{>{\centering\arraybackslash}m{\ablwidth}>{\centering\arraybackslash}m{55pt}}@{}}
\toprule
 & \multicolumn{2}{c}{\textbf{Clustering}}
 & \multicolumn{2}{c}{\textbf{Routing}}
 & \multicolumn{2}{c}{\textbf{Anchored Compression}}
 & \multicolumn{2}{c}{\textbf{Adapter Training}} \\
\cmidrule(lr){2-3}\cmidrule(lr){4-5}\cmidrule(lr){6-7}\cmidrule(lr){8-9}
\textbf{Dataset} & \textbf{$k$-means} & \shortstack{\textbf{Shuffled}\\\textbf{assignments}}
& \shortstack{\textbf{Nearest}\\\textbf{center}} & \shortstack{\textbf{Shuffled}\\\textbf{routes}}
& \shortstack{\textbf{Grade}\\\textbf{anchors}} & \shortstack{\textbf{Uniform}\\\textbf{sampling}}
& \shortstack{\textbf{With}\\\textbf{fine-tuning}} & \shortstack{\textbf{W/O}\\\textbf{fine-tuning}} \\
\midrule
MovieLens 1M & \shortstack[c]{\textbf{68.56}\\[1pt]{\scriptsize [66.54, 70.50]}} & \shortstack[c]{67.98\hspace{2.7pt}{\scriptsize ($-$0.85\%)}\\[1pt]{\scriptsize [65.94, 69.92]}} & \shortstack[c]{\textbf{68.56}\\[1pt]{\scriptsize [66.54, 70.50]}} & \shortstack[c]{67.78\hspace{2.7pt}{\scriptsize ($-$1.14\%)}\\[1pt]{\scriptsize [65.77, 69.68]}} & \shortstack[c]{\textbf{68.56}\\[1pt]{\scriptsize [66.54, 70.50]}} & \shortstack[c]{66.66\hspace{2.7pt}{\scriptsize ($-$2.78\%)}\\[1pt]{\scriptsize [64.60, 68.61]}} & \shortstack[c]{\textbf{68.56}\\[1pt]{\scriptsize [66.54, 70.50]}} & \shortstack[c]{67.32\hspace{2.7pt}{\scriptsize ($-$1.81\%)}\\[1pt]{\scriptsize [65.27, 69.28]}} \\[3pt]
Istella & \shortstack[c]{77.22\\[1pt]{\scriptsize [73.44, 80.77]}} & \shortstack[c]{\textbf{77.29}\hspace{2.7pt}{\scriptsize ($+$0.08\%)}\\[1pt]{\scriptsize [73.47, 80.82]}} & \shortstack[c]{\textbf{77.22}\\[1pt]{\scriptsize [73.44, 80.77]}} & \shortstack[c]{75.01\hspace{2.7pt}{\scriptsize ($-$2.86\%)}\\[1pt]{\scriptsize [71.05, 78.66]}} & \shortstack[c]{\textbf{77.22}\\[1pt]{\scriptsize [73.44, 80.77]}} & \shortstack[c]{70.97\hspace{2.7pt}{\scriptsize ($-$8.09\%)}\\[1pt]{\scriptsize [66.91, 74.72]}} & \shortstack[c]{\textbf{77.22}\\[1pt]{\scriptsize [73.44, 80.77]}} & \shortstack[c]{75.87\hspace{2.7pt}{\scriptsize ($-$1.75\%)}\\[1pt]{\scriptsize [72.08, 79.35]}} \\[3pt]
Yahoo! Set 1 & \shortstack[c]{\textbf{69.55}\\[1pt]{\scriptsize [66.56, 72.49]}} & \shortstack[c]{68.78\hspace{2.7pt}{\scriptsize ($-$1.11\%)}\\[1pt]{\scriptsize [65.80, 71.68]}} & \shortstack[c]{\textbf{69.55}\\[1pt]{\scriptsize [66.56, 72.49]}} & \shortstack[c]{67.61\hspace{2.7pt}{\scriptsize ($-$2.79\%)}\\[1pt]{\scriptsize [64.61, 70.53]}} & \shortstack[c]{\textbf{69.55}\\[1pt]{\scriptsize [66.56, 72.49]}} & \shortstack[c]{69.15\hspace{2.7pt}{\scriptsize ($-$0.58\%)}\\[1pt]{\scriptsize [66.12, 72.09]}} & \shortstack[c]{\textbf{69.55}\\[1pt]{\scriptsize [66.56, 72.49]}} & \shortstack[c]{69.02\hspace{2.7pt}{\scriptsize ($-$0.77\%)}\\[1pt]{\scriptsize [65.99, 71.99]}} \\[3pt]
MSLR-WEB30K & \shortstack[c]{\textbf{50.27}\\[1pt]{\scriptsize [46.92, 53.50]}} & \shortstack[c]{49.53\hspace{2.7pt}{\scriptsize ($-$1.46\%)}\\[1pt]{\scriptsize [46.27, 52.71]}} & \shortstack[c]{\textbf{50.27}\\[1pt]{\scriptsize [46.92, 53.50]}} & \shortstack[c]{47.71\hspace{2.7pt}{\scriptsize ($-$5.10\%)}\\[1pt]{\scriptsize [44.60, 50.68]}} & \shortstack[c]{\textbf{50.27}\\[1pt]{\scriptsize [46.92, 53.50]}} & \shortstack[c]{48.97\hspace{2.7pt}{\scriptsize ($-$2.58\%)}\\[1pt]{\scriptsize [45.81, 52.04]}} & \shortstack[c]{\textbf{50.27}\\[1pt]{\scriptsize [46.92, 53.50]}} & \shortstack[c]{48.66\hspace{2.7pt}{\scriptsize ($-$3.20\%)}\\[1pt]{\scriptsize [45.47, 51.74]}} \\[3pt]
ESCI US & \shortstack[c]{80.37\\[1pt]{\scriptsize [77.75, 82.87]}} & \shortstack[c]{\textbf{80.43}\hspace{2.7pt}{\scriptsize ($+$0.08\%)}\\[1pt]{\scriptsize [77.80, 82.97]}} & \shortstack[c]{\textbf{80.37}\\[1pt]{\scriptsize [77.75, 82.87]}} & \shortstack[c]{80.10\hspace{2.7pt}{\scriptsize ($-$0.33\%)}\\[1pt]{\scriptsize [77.49, 82.58]}} & \shortstack[c]{\textbf{80.37}\\[1pt]{\scriptsize [77.75, 82.87]}} & \shortstack[c]{80.04\hspace{2.7pt}{\scriptsize ($-$0.41\%)}\\[1pt]{\scriptsize [77.37, 82.58]}} & \shortstack[c]{\textbf{80.37}\\[1pt]{\scriptsize [77.75, 82.87]}} & \shortstack[c]{80.11\hspace{2.7pt}{\scriptsize ($-$0.32\%)}\\[1pt]{\scriptsize [77.52, 82.56]}} \\[3pt]
ESCI Spain & \shortstack[c]{\textbf{78.79}\\[1pt]{\scriptsize [76.14, 81.40]}} & \shortstack[c]{78.62\hspace{2.7pt}{\scriptsize ($-$0.21\%)}\\[1pt]{\scriptsize [75.98, 81.23]}} & \shortstack[c]{\textbf{78.79}\\[1pt]{\scriptsize [76.14, 81.40]}} & \shortstack[c]{78.48\hspace{2.7pt}{\scriptsize ($-$0.39\%)}\\[1pt]{\scriptsize [75.82, 81.07]}} & \shortstack[c]{\textbf{78.79}\\[1pt]{\scriptsize [76.14, 81.40]}} & \shortstack[c]{78.26\hspace{2.7pt}{\scriptsize ($-$0.67\%)}\\[1pt]{\scriptsize [75.60, 80.88]}} & \shortstack[c]{\textbf{78.79}\\[1pt]{\scriptsize [76.14, 81.40]}} & \shortstack[c]{78.27\hspace{2.7pt}{\scriptsize ($-$0.66\%)}\\[1pt]{\scriptsize [75.69, 80.78]}} \\[3pt]
ESCI Japan & \shortstack[c]{\textbf{83.11}\\[1pt]{\scriptsize [80.90, 85.13]}} & \shortstack[c]{82.69\hspace{2.7pt}{\scriptsize ($-$0.51\%)}\\[1pt]{\scriptsize [80.46, 84.73]}} & \shortstack[c]{\textbf{83.11}\\[1pt]{\scriptsize [80.90, 85.13]}} & \shortstack[c]{82.89\hspace{2.7pt}{\scriptsize ($-$0.27\%)}\\[1pt]{\scriptsize [80.70, 84.90]}} & \shortstack[c]{\textbf{83.11}\\[1pt]{\scriptsize [80.90, 85.13]}} & \shortstack[c]{82.89\hspace{2.7pt}{\scriptsize ($-$0.27\%)}\\[1pt]{\scriptsize [80.66, 84.92]}} & \shortstack[c]{\textbf{83.11}\\[1pt]{\scriptsize [80.90, 85.13]}} & \shortstack[c]{82.85\hspace{2.7pt}{\scriptsize ($-$0.32\%)}\\[1pt]{\scriptsize [80.66, 84.87]}} \\[3pt]
Jester & \shortstack[c]{\textbf{65.50}\\[1pt]{\scriptsize [63.12, 67.82]}} & \shortstack[c]{65.10\hspace{2.7pt}{\scriptsize ($-$0.61\%)}\\[1pt]{\scriptsize [62.70, 67.40]}} & \shortstack[c]{\textbf{65.50}\\[1pt]{\scriptsize [63.12, 67.82]}} & \shortstack[c]{65.02\hspace{2.7pt}{\scriptsize ($-$0.73\%)}\\[1pt]{\scriptsize [62.63, 67.34]}} & \shortstack[c]{\textbf{65.50}\\[1pt]{\scriptsize [63.12, 67.82]}} & \shortstack[c]{63.30\hspace{2.7pt}{\scriptsize ($-$3.36\%)}\\[1pt]{\scriptsize [61.06, 65.46]}} & \shortstack[c]{\textbf{65.50}\\[1pt]{\scriptsize [63.12, 67.82]}} & \shortstack[c]{64.47\hspace{2.7pt}{\scriptsize ($-$1.57\%)}\\[1pt]{\scriptsize [62.18, 66.70]}} \\[3pt]
\midrule
\textbf{Mean} & \shortstack[c]{\textbf{71.67}\\[1pt]{\scriptsize [70.68, 72.64]}} & \shortstack[c]{71.30\hspace{2.7pt}{\scriptsize ($-$0.51\%)}\\[1pt]{\scriptsize [70.33, 72.27]}} & \shortstack[c]{\textbf{71.67}\\[1pt]{\scriptsize [70.68, 72.64]}} & \shortstack[c]{70.57\hspace{2.7pt}{\scriptsize ($-$1.53\%)}\\[1pt]{\scriptsize [69.58, 71.54]}} & \shortstack[c]{\textbf{71.67}\\[1pt]{\scriptsize [70.68, 72.64]}} & \shortstack[c]{70.03\hspace{2.7pt}{\scriptsize ($-$2.29\%)}\\[1pt]{\scriptsize [69.03, 70.99]}} & \shortstack[c]{\textbf{71.67}\\[1pt]{\scriptsize [70.68, 72.64]}} & \shortstack[c]{70.82\hspace{2.7pt}{\scriptsize ($-$1.19\%)}\\[1pt]{\scriptsize [69.87, 71.77]}} \\[3pt]
\bottomrule
\end{tabular}
\par\vspace{8pt}
\begin{tabular*}{\linewidth}{@{\extracolsep{\fill}}lcccc@{}}
\toprule
\multicolumn{5}{c}{\textbf{TFM-Rank minus ablation in NDCG@10 points [95\% CI]}} \\
\midrule
\textbf{Dataset} & \textbf{Clustering} & \textbf{Routing} & \textbf{Anchored Compression} & \textbf{Adapter Training} \\
\midrule
MovieLens 1M & $+0.58$\,{\scriptsize $[+0.20, +0.96]$} & $+0.78$\,{\scriptsize $[+0.35, +1.21]$} & $+1.90$\,{\scriptsize $[+1.45, +2.36]$} & $+1.24$\,{\scriptsize $[+0.89, +1.61]$} \\
Istella & $-0.06$\,{\scriptsize $[-0.83, +0.70]$} & $+2.21$\,{\scriptsize $[+1.31, +3.11]$} & $+6.25$\,{\scriptsize $[+4.70, +7.83]$} & $+1.35$\,{\scriptsize $[+0.78, +1.93]$} \\
Yahoo! Set 1 & $+0.77$\,{\scriptsize $[+0.15, +1.39]$} & $+1.94$\,{\scriptsize $[+1.14, +2.73]$} & $+0.40$\,{\scriptsize $[-0.18, +1.00]$} & $+0.54$\,{\scriptsize $[-0.05, +1.14]$} \\
MSLR-WEB30K & $+0.73$\,{\scriptsize $[+0.07, +1.40]$} & $+2.56$\,{\scriptsize $[+1.72, +3.40]$} & $+1.30$\,{\scriptsize $[+0.49, +2.11]$} & $+1.61$\,{\scriptsize $[+0.97, +2.26]$} \\
ESCI US & $-0.07$\,{\scriptsize $[-0.36, +0.21]$} & $+0.27$\,{\scriptsize $[-0.04, +0.59]$} & $+0.33$\,{\scriptsize $[+0.02, +0.65]$} & $+0.25$\,{\scriptsize $[-0.32, +0.79]$} \\
ESCI Spain & $+0.17$\,{\scriptsize $[-0.05, +0.38]$} & $+0.31$\,{\scriptsize $[+0.09, +0.55]$} & $+0.53$\,{\scriptsize $[+0.17, +0.92]$} & $+0.52$\,{\scriptsize $[-0.11, +1.17]$} \\
ESCI Japan & $+0.42$\,{\scriptsize $[+0.21, +0.64]$} & $+0.23$\,{\scriptsize $[+0.01, +0.45]$} & $+0.22$\,{\scriptsize $[-0.16, +0.61]$} & $+0.27$\,{\scriptsize $[-0.11, +0.68]$} \\
Jester & $+0.40$\,{\scriptsize $[+0.11, +0.69]$} & $+0.48$\,{\scriptsize $[+0.24, +0.72]$} & $+2.20$\,{\scriptsize $[+1.49, +2.91]$} & $+1.03$\,{\scriptsize $[+0.69, +1.37]$} \\
\midrule
\textbf{Mean} & $+0.37$\,{\scriptsize $[+0.20, +0.53]$} & $+1.10$\,{\scriptsize $[+0.89, +1.29]$} & $+1.64$\,{\scriptsize $[+1.38, +1.91]$} & $+0.85$\,{\scriptsize $[+0.67, +1.04]$} \\
\bottomrule
\end{tabular*}
\end{table}

\end{document}